\makeatletter

\PassOptionsToPackage{svgnames}{xcolor}

\PassOptionsToPackage{noend}{algorithmic}
\PassOptionsToPackage{noend}{algpseudocode}

\AddToHook{package/lineno/before}{\RequirePackage{amsmath}}

\AtBeginDocument{
  \@ifpackageloaded{theapa}{
    \NewDocumentCommand{\citet}{o m}{
      \IfNoValueTF{#1}
        {\citeauthor{#2} (\citeyear{#2})}
        {\citeauthor{#2} (\citeyear[#1]{#2})}
    }
    \NewDocumentCommand{\citep}{o m}{
      \IfNoValueTF{#1}
        {\cite{#2}}
        {\cite[#1]{#2}}
    }
  }{
  }
}

\AddToHook{package/algorithmic/after}{
  \renewcommand{\algorithmiccomment}[1]{\hfill \# #1}
  \def\State\STATE
  \def\If\IF
  \def\Then\THEN
  \def\Elsif\ELSIF
  \def\Else\ELSE
  \def\Endif\ENDIF
  \def\For\FOR
  \def\Forall\FORALL
  \def\Do\DO
  \def\Endfor\ENDFOR
  \def\While\WHILE
  \def\Endwhile\ENDWHILE
  \def\Repeat\REPEAT
  \def\Until\UNTIL
  \def\Return\RETURN
  \def\Require\REQUIRE
  \def\Ensure\ENSURE
  \def\Comment\COMMENT
}

\AddToHook{package/algpseudocode/after}{
  \algrenewcommand\algorithmicindent{0.7em}
  \algrenewcommand{\algorithmiccomment}[1]{\hfill \# #1}
  \algblockdefx[method]{Method}{EndMethod}[2]{\textbf{method} \textsc{#1} (#2)}{\algorithmicend}
  \ifthenelse{\equal{\ALG@noend}{t}}
   {
   \algtext*{EndMethod}
   }{}
  \algblockdefx[flet]{Flet}{EndFlet}[2]{\textbf{function} \textsc{#1} (#2)}{\algorithmicend}
  \ifthenelse{\equal{\ALG@noend}{t}}
   {
   \algtext*{EndFlet}
   }{}
  \algblockdefx[try]{Try}{EndTry}[0]{\textbf{try}}{\algorithmicend}
  \ifthenelse{\equal{\ALG@noend}{t}}
   {
   \algtext*{EndTry}
   }{}
  \algblockdefx[except]{Except}{EndExcept}[2]{\textbf{except} \textsc{#1} \textbf{as} #2}{\algorithmicend}
  \ifthenelse{\equal{\ALG@noend}{t}}
   {
   \algtext*{EndExcept}
   }{}
  \algblockdefx[finally]{Finally}{EndFinally}[0]{\textbf{finally}}{\algorithmicend}
  \ifthenelse{\equal{\ALG@noend}{t}}
   {
   \algtext*{EndFinally}
   }{}
  \def\STATE\State
  \def\IF\If
  \def\THEN\Then
  \def\ELSIF\ElsIf
  \def\ELSE\Else
  \def\ENDIF\EndIf
  \def\FOR\For
  \def\FORALL\ForAll
  \def\DO\Do
  \def\ENDFOR\EndFor
  \def\WHILE\While
  \def\ENDWHILE\EndWhile
  \def\REPEAT\Repeat
  \def\UNTIL\Until
  \def\RETURN\Return
  \def\REQUIRE\Require
  \def\ENSURE\Ensure
  \def\COMMENT\Comment
}

\makeatother

\documentclass[10pt,letterpaper]{article}
\usepackage{aaai26}
\usepackage{times}
\usepackage{helvet}
\usepackage{courier}
\makeatletter
\@ifpackageloaded{theapa}{
}{
 \usepackage{natbib}
}
\makeatother

\usepackage{xparse}

\usepackage{amsmath}
\usepackage{amsthm}
\usepackage{amssymb}
\usepackage{amsfonts}

\usepackage{tabularx}
\usepackage{booktabs}   
\usepackage{multirow}
\usepackage{subfigure}
\makeatletter
\@ifundefined{nocopyright}{\usepackage{wrapfig}}{}
\makeatother
\usepackage{enumitem}
\setitemize{noitemsep,topsep=0pt,parsep=0pt,partopsep=0pt}
\setenumerate{noitemsep,topsep=0pt,parsep=0pt,partopsep=0pt}
\setdescription{noitemsep,topsep=0pt,parsep=0pt,partopsep=0pt}
\setlist{noitemsep,topsep=0pt,parsep=0pt,partopsep=0pt}

\usepackage{manfnt}             

\usepackage{xspace}             
\usepackage{relsize}            
\usepackage{adjustbox}          
\usepackage{diagbox}            
\usepackage{pdflscape}          

\usepackage{microtype}

\usepackage{graphicx}
\usepackage{url}
\usepackage{comment}            
\usepackage{xcolor}             
\usepackage{colortbl}

\usepackage{algorithm}
\usepackage{algorithmic} 

\usepackage[colorlinks=true, linkcolor=blue, citecolor=blue, urlcolor=blue]{hyperref}

\usepackage{bm}
\usepackage{alphabeta}          
\usepackage{stmaryrd}

\def\eqref#1{equation~\ref{#1}}

\def\1{\bm{1}}
\def\0{\bm{0}}

\def\rh{{\textnormal{h}}}

\DeclareMathAlphabet{\mathsfit}{\encodingdefault}{\sfdefault}{m}{sl}
\SetMathAlphabet{\mathsfit}{bold}{\encodingdefault}{\sfdefault}{bx}{n}

\def\gG{{\mathcal{G}}}

\def\E{{\mathbb{E}}}

\def\N{{\mathcal{N}}}

\def\R{{\mathbb{R}}}

\def\Z{{\mathbb{Z}}}

\newcommand{\Var}{\mathrm{Var}}

\DeclareMathOperator*{\argmax}{arg\,max}
\DeclareMathOperator*{\argmin}{arg\,min}

\newcommand{\brackets}[1]{{\left[#1\right]}}
\newcommand{\braces}[1]{{\left\{#1\right\}}}
\newcommand{\parens}[1]{{\left(#1\right)}}

\newcommand{\dbrackets}[1]{{\left\llbracket#1\right\rrbracket}}

\newcommand{\then}{\therefore \qquad}

\NewDocumentCommand{\diffby}{s m O{}}{
 \IfBooleanTF{#1}
  {\frac{\partial#3}{\partial#2}}
  {\frac{d#3}{d#2}}
}

\newcommand{\satisfies}{\vDash}

\RenewDocumentCommand{\to}{o o}{
 \IfNoValueTF{#1}
  {\rightarrow}
  {\IfNoValueTF{#2}
   {\xrightarrow{#1}}
   {\xrightarrow[#2]{#1}}}
}

\NewDocumentCommand{\affect}{o o}{
 \IfNoValueTF{#1}
  {\rightsquigarrow}
  {
   \IfNoValueTF{#2}
   {\rightsquigarrow^{#1}}
   {\rightsquigarrow^{#1}_{#2}}
  }
}

\renewcommand{\then}{\Rightarrow}

\renewcommand{\iff}{\Leftrightarrow}

\newcommand{\iid}{i.i.d.\xspace}

\newcommand{\lomax}{\mathrm{Lomax}}
\newcommand{\symlomax}{\mathrm{SymLomax}}

\makeatletter

\usepackage{pdftexcmds}
\usepackage{etoolbox}
\newtoggle{dev}
\togglefalse{dev}

\ifcase\pdf@shellescape
  \or
  \toggletrue{dev}
  \or
\fi

\newcommand{\todo}[1]{\iftoggle{dev}{\red{\textbf{#1}}}{}}

\usepackage{stackengine}
\stackMath
\newcommand\tsup[2][2]{
 \def\useanchorwidth{T}
  \ifnum#1>1
    \stackon[-.5pt]{\tsup[\numexpr#1-1\relax]{#2}}{\scriptscriptstyle\sim}
  \else
    \stackon[.5pt]{#2}{\scriptscriptstyle\sim}
  \fi
}

\newcommand{\function}[1]{\textsc{#1}}

\newcommand{\mycolor}[2]{\textcolor{#1}{#2}}

\newcommand{\red}[1]{\mycolor{red}{#1}}

\def\_{\\[-0.3em]}

\newlength{\maxwidth}

\newtheorem{stmt}{Statement}

\newtheorem{defi}[stmt]{Definition}

\newtheorem{theo}[stmt]{Theorem}
\newtheorem{lemma}[stmt]{Lemma}
\newtheorem{corollary}[stmt]{Corollary}

\newtheorem{model}[stmt]{Model}
\theoremstyle{remark}

\theoremstyle{plain}
\newenvironment{restate}[3][restated]{\begin{trivlist}\item[\hskip\labelsep\textbf{#2~\@myref{#3} (#1).}]
  \protected@edef\@currentlabel{\getrefnumber{#3}}\ifdefined\phantomsection\phantomsection\fi\label{#3-restate}\itshape}{\end{trivlist}}

\let\@myref\ref

\renewcommand{\ref}[1]{\@myref{#1}\iftoggle{dev}{\todo{(Do not use ``ref'' directly!)}}{}}

\newcommand{\refsec}[1]{Sec.\,\@myref{#1}}
\newcommand{\refseq}[1]{Sec.\,\@myref{#1}}
\newcommand{\refig}[1]{Fig.\,\@myref{#1}}
\newcommand{\reftbl}[1]{Table \@myref{#1}}
\newcommand{\refstep}[1]{Step \@myref{#1}}
\newcommand{\refalgo}[1]{Alg.\,\@myref{#1}}
\newcommand{\refchap}[1]{Chap.\,\@myref{#1}}
\newcommand{\reflst}[1]{List \@myref{#1}}
\newcommand{\refeq}[1]{Eq.\,\@myref{#1}} 

\newcommand{\reftheo}[1]{Thm.\,\@myref{#1}}
\newcommand{\refline}[1]{line\,\@myref{#1}}
\newcommand{\refdef}[1]{Def.\, \@myref{#1}}
\newcommand{\refex}[1]{Example\,\@myref{#1}}
\newcommand{\refconv}[1]{Conv.\,\@myref{#1}}
\newcommand{\reffact}[1]{Fact.\,\@myref{#1}}
\newcommand{\reflemma}[1]{Lemma.\,\@myref{#1}}
\newcommand{\refcorol}[1]{Col.\,\@myref{#1}}
\newcommand{\refremark}[1]{Remark\,\@myref{#1}}
\newcommand{\refmodel}[1]{Model\,\@myref{#1}}
\newcommand{\refapp}[1]{Appendix\,\@myref{#1}}

\newcommand{\refsecs}[2]{Sec.\,\@myref{#1}-\@myref{#2}}
\newcommand{\refseqs}[2]{Sec.\,\@myref{#1}-\@myref{#2}}
\newcommand{\refigs}[2]{Fig.\,\@myref{#1}-\@myref{#2}}
\newcommand{\reftbls}[2]{Tables \@myref{#1}-\@myref{#2}}
\newcommand{\refsteps}[2]{Steps \@myref{#1}-\@myref{#2}}
\newcommand{\refalgos}[2]{Alg.\,\@myref{#1}-\@myref{#2}}
\newcommand{\refchaps}[2]{Chap.\,\@myref{#1}-\@myref{#2}}
\newcommand{\reflsts}[2]{Lists \@myref{#1}-\@myref{#2}}
\newcommand{\refeqs}[2]{Eq.\,\@myref{#1}-\@myref{#2}}
\newcommand{\refpages}[2]{p.\pageref{#1}-\@myref{#2}}
\newcommand{\reftheos}[2]{Thm.\,\@myref{#1}-\@myref{#2}}
\newcommand{\reflines}[2]{line\,\@myref{#1}-\@myref{#2}}
\newcommand{\refdefs}[2]{Def.\,\@myref{#1}-\@myref{#2}}
\newcommand{\refexs}[2]{Example\,\@myref{#1}-\@myref{#2}}
\newcommand{\refconvs}[2]{Conv.\,\@myref{#1}-\@myref{#2}}
\newcommand{\reffacts}[2]{Facts.\,\@myref{#1}-\@myref{#2}}
\newcommand{\reflemmas}[2]{Lemma.\,\@myref{#1}-\@myref{#2}}
\newcommand{\refcorols}[2]{Col.\,\@myref{#1}-\@myref{#2}}
\newcommand{\refremarks}[2]{Remark\,\@myref{#1}-\@myref{#2}}
\newcommand{\refmodels}[2]{Models\,\@myref{#1}-\@myref{#2}}
\newcommand{\refapps}[2]{Appendix\,\@myref{#1}-\@myref{#2}}

\newcounter{list}[section]

\makeatother

\makeatletter

\newcommand{\pre}{\function{pre}}

\newcommand{\adde}{\function{add}}
\newcommand{\dele}{\function{del}}
\newcommand{\cost}{\function{cost}}

\def\hash{\text{\relsize{-1}\#}}
\newcommand{\ar}[1]{\hash{}#1}

\newcommand{\lsota}{state-of-the-art\xspace}  

\newcommand{\astar}{\ifmmode{A^*}\else{A$^*$}\fi\xspace}
\newcommand{\idastar}{\ifmmode{IDA^*}\else{IDA$^*$}\fi\xspace}
\newcommand{\gbfs}{\ifmmode{\mathrm{GBFS}}\else{GBFS}\fi\xspace}
\NewDocumentCommand{\uct}{s}{\ifmmode{\mathrm{UCT}{\IfBooleanT{#1}{^*}}}\else{UCT{\IfBooleanT{#1}{*}}}\fi\xspace}
\NewDocumentCommand{\guct}{s}{\ifmmode{\mathrm{GUCT}{\IfBooleanT{#1}{^*}}}\else{GUCT{\IfBooleanT{#1}{*}}}\fi\xspace}

\newcommand{\hs}{h^{*}} 
\newcommand{\hwm}{h_{\mathrm{hw}}}

\newcommand{\beff}{b_{\mathrm{eff}}} 
\newcommand{\gbar}{\bar{\delta}} 
\newcommand{\gsub}{\underline{\delta}} 

\newcommand{\newheuristic}[2]{
 \def#1{
  \relax\ifmmode
  h^\mathrm{#2}\xspace
  \else
  \text{#2}\xspace
  \fi
 }
}

\newheuristic{\lmcut}{LMcut}
\newheuristic{\mands}{M\&S}
\newheuristic{\pdb}{PDB}
\newheuristic{\ff}{FF}
\newheuristic{\ce}{CEA}
\newheuristic{\cg}{CG}
\newheuristic{\gc}{GC}
\newheuristic{\ad}{add}
\newheuristic{\hmax}{max}
\newheuristic{\lc}{LC}
\newheuristic{\blind}{blind}

\newcommand{\newlearnedheuristic}[2]{
 \def#1{
  \relax\ifmmode
  H^\mathrm{#2}\xspace
  \else
  \text{#2}\xspace
  \fi
 }
}

\newlearnedheuristic{\Hlmcut}{LMcut}
\newlearnedheuristic{\Hmands}{M\&S}
\newlearnedheuristic{\Hpdb}{PDB}
\newlearnedheuristic{\Hff}{FF}
\newlearnedheuristic{\Hce}{CEA}
\newlearnedheuristic{\Hcg}{CG}
\newlearnedheuristic{\Had}{add}
\newlearnedheuristic{\Hmax}{max}
\newlearnedheuristic{\Hlc}{LC}
\newlearnedheuristic{\Hblind}{blind}

\newcommand{\newUnitCostHeuristic}[2]{
 \def#1{
  \relax\ifmmode
  \hat{h}^\mathrm{#2}\xspace
  \else
  \text{#2}\xspace
  \fi
 }
}

\newUnitCostHeuristic{\lmcuto}{LMcut}
\newUnitCostHeuristic{\mandso}{M\&S}
\newUnitCostHeuristic{\ffo}{FF}
\newUnitCostHeuristic{\ceo}{CEA}
\newUnitCostHeuristic{\cgo}{CG}
\newUnitCostHeuristic{\ado}{add}
\newUnitCostHeuristic{\gco}{GoalCount}
\newUnitCostHeuristic{\lco}{LC}

\newcommand{\newrandomheuristic}[2]{
 \def#1{
  \ifmmode
  \rh^\mathrm{#2}\xspace
  \else
  \text{#2}\xspace
  \fi
 }
}

\newrandomheuristic{\rlmcut}{LMcut}
\newrandomheuristic{\rmands}{M\&S}
\newrandomheuristic{\rpdb}{PDB}
\newrandomheuristic{\rff}{FF}
\newrandomheuristic{\rce}{CEA}
\newrandomheuristic{\rcg}{CG}
\newrandomheuristic{\rad}{add}
\newrandomheuristic{\rhmax}{max}
\newrandomheuristic{\rlc}{LC}

\makeatother

\usepackage{etoolbox}
\usepackage{xkeyval}
\makeatletter

\def\strips@initialize{
\def\@transitiononly{0}
\def\@conditiontype{0}
\def\@usecondeffect{0}
\def\@cost{0}
\def\@useaxiom{0}
\def\@lifted{0}
\def\@track{0}
}

\define@key{strips}{transition-only}[]{\def\@transitiononly{1}}
\define@key{strips}{negative-preconditions}[]{\def\@conditiontype{1}}
\define@key{strips}{disjunctive-preconditions}[]{\def\@conditiontype{2}}
\define@key{strips}{conditional-effects}[]{\def\@usecondeffect{1}}
\define@key{strips}{action-costs}[]{\ifnumcomp{\@cost}{<}{1}{\def\@cost{1}}{}}
\define@key{strips}{unitcost}[]{\ifnumcomp{\@cost}{<}{2}{\def\@cost{2}}{}}
\define@key{strips}{derived-predicates}[]{\def\@useaxiom{1}}
\define@key{strips}{lifted}[]{\def\@lifted{1}}
\define@key{strips}{optimal}[]{\ifnumcomp{\@track}{<}{1}{\def\@track{1}}{}}
\define@key{strips}{satisficing}[]{\ifnumcomp{\@track}{<}{2}{\def\@track{2}}{}}
\define@key{strips}{agile}[]{\ifnumcomp{\@track}{<}{3}{\def\@track{3}}{}}

\def\conditionset{
\if\@useaxiom0
P
\else
P\cup P_X
\fi
}

\let\satisfies@orig\satisfies

\def\satisfies{
\if\@conditiontype0
\supseteq
\else
\satisfies@orig
\fi
}

\def\condition{
\if\@conditiontype0
\conditionset
\else
\mathcal{F}(\conditionset)
\fi
}

\def\ga{
\if\@lifted0
a
\else
a^{\dagger}
\fi
}

\def\applyformula{
\if\@usecondeffect0
(s \setminus \dele(a)) \cup \adde(a)
\else
(s
 \setminus \braces{e \mid (c \triangleright e) \in \dele(\ga), c\satisfies s})
 \cup      \braces{e \mid (c \triangleright e) \in \adde(\ga), c\satisfies s}
\fi
}

\NewDocumentCommand{\strips}{O{}}{
\strips@initialize
\setkeys{strips}{#1}
\if\@lifted1
  \strips@propositional\par
  \strips@lifted
\else
  \strips@propositional
\fi
}

\newcommand{\strips@propositional}{
\if\@conditiontype1
Given a set of propositional variables $V$,
let $\mathcal{F}(V)$ be a propositional formula consisting of $V$ and
logical operations $\braces{\land,\lnot}$.
\fi
\if\@conditiontype2
Given a set of propositional variables $V$,
let $\mathcal{F}(V)$ be a propositional formula consisting of $V$ and
logical operations $\braces{\land,\lor,\lnot}$.
\fi
\if\@useaxiom0
We define a propositional STRIPS Planning problem
as a 4-tuple $\brackets{P,A,I,G}$
where
 $P$ is a set of propositional variables,
 $A$ is a set of actions,
 $I\subseteq P$ is the initial state, and
 $G\subseteq \conditionset$ is a goal condition.
\else
We define a propositional STRIPS Planning problem
as a 6-tuple $\brackets{P,A,X,P_X,I,G}$
where
 $P$ is a set of propositions,
 $A$ is a set of actions,
 $X$ is a set of axioms,
 $P_X$ is a set of derived propositions ($P\cap P_X=\emptyset$),
 $I\subseteq P$ is the initial state, and
 $G\subseteq \conditionset$ is a goal condition.
\fi
\ifnumcomp{\@transitiononly}{>}{0}{
We omit the details of action applications as they are not important in this paper.
It suffices to say an action $a\in A$ transitions from a state $s\subseteq P$ to a successor $s'=a(s)\subseteq P$.
}{
\ifnumcomp{\@cost}{<}{1}{
Each action $a\in A$ is a 3-tuple $\brackets{\pre(a),\adde(a),\dele(a)}$ where
}{
Each action $a\in A$ is a 4-tuple $\brackets{\pre(a),\adde(a),\dele(a),\cost(a)}$ where
$\cost(a) \in \Z^{0+}$ is a cost\ifnumcomp{\@cost}{=}{2}{ (We assume unit-cost: $\forall a\in A; \cost(a)=1$)}{},
}
$\pre(a) \subseteq \condition$ is a precondition and
\if\@usecondeffect0
$\adde(a), \dele(a)\subseteq P$ are the add-effects and delete-effects.
\else
$\adde(a), \dele(a)$ are the add-effects and delete-effects.
Each effect is denoted as $c \triangleright e$ where
$c \in \condition$ is an \emph{effect condition} and
$e \in P$.
\fi
\if\@useaxiom1
The set of axioms $X$ consists of clauses $f \Rightarrow p$ where
$f \in \condition$ is a body and $p \in P_X$ is a head.
\fi
A state $s\subseteq \conditionset$ is a set of true propositions
(all of $P\setminus s$ is false),
an action $a$ is \emph{applicable} when $s \satisfies \pre(a)$ (read: $s$ \emph{satisfies} $\pre(a)$),
and applying action $a$ to $s$ yields a new successor state
\if\@useaxiom0
$a(s) = \applyformula$.
\else
$a(s)$.
To compute $a(s)$, we first obtain a non-derived state
$s' \gets \applyformula \setminus P_X $.
Then we perform a fix-point calculation
$s' \gets s' \cup \braces{p \in P_X \mid (f\Rightarrow p)\in X \land s \satisfies f}$.
\fi
\par
}                               
The task of classical planning is to find a sequence of actions called a \emph{plan} $(\ga_1,\cdots,\ga_n)$
where, for $1\leq t\leq n$,
 $s_0=I$,
 \ifnumcomp{\@transitiononly}{>}{0}{}{$s_t\satisfies \pre(a_{t+1})$,}
 $s_{t+1}=a_{t+1}(s_t)$,
 and $s_n\satisfies G$.
\ifnumcomp{\@track}{>}{0}{
 A plan is \emph{optimal} if
 \ifnumcomp{\@cost}{<}{1}{
   there is no shorter plan.
 }{
   there is no plan with a lower cost $\sum_t \cost(a_t)$.
 }
 \ifnumcomp{\@track}{>}{1}{
   A plan is otherwise called \emph{satisficing}.
   \ifnumcomp{\@track}{>}{2}{
     In particular, a problem setting that completely ignores the solution quality is called \emph{agile} setting,
     while \emph{satisficing} setting implies that the solver still attempts to find a
     \ifnumcomp{\@cost}{<}{1}{shorter}{cheaper}
     plan.
     This paper focuses on the \emph{agile} setting.
   }{
     This paper focuses on the \emph{satisficing} setting.
   }
 }{}
}{}
}

\newcommand{\strips@lifted}{
In \emph{Lifted STRIPS}, each propositional variable is an \emph{instantiation}/\emph{grounding} of
a first-order logic predicate.
Each predicate $p(x_1,\ldots,x_{\ar{p}})$ is parameterized by a list of parameters/variables/arguments $X=(x_1,\ldots,x_{\ar{p}})$,
where $\ar{p}$ is an \emph{arity} of $p$.
A proposition is obtained by substituting each $x_i$ with an \emph{object} in a set $O$.
Each $p$ therefore has $O^{\ar{p}}$ instantiations.
Similarly, each action $a\in A$ is now called a \emph{ground action},
which is an instantiation of a \emph{lifted action} $a(x_1,\ldots,x_{\ar{p}})$ parameterized by $\ar{a}$ parameters.
A ground action is obtained by substituting the arguments as well as
the parameters used in the preconditions and the effects.
}

\makeatother

\usepackage{etoolbox}
\usepackage{xkeyval}
\makeatletter

\long\def\addto#1#2#3{
  \ifinlist{#3}{#1}{
  }{
    \listadd{#1}{#3}
    \ifdefempty#2{
     \expandafter\def\expandafter#2\expandafter{#2#3}
    }{
     \expandafter\def\expandafter#2\expandafter{#2,#3}
    }
  }
}

\define@key{heuristics}{ff}[1]{
 \def\heuristics@ff{#1}
 \ifnumcomp{\heuristics@ff}{>}{0}{
  \addto{\heuristiclist}{\heuristicstr}{\ff}
  \addto{\heuristiccitelist}{\heuristiccitestr}{hoffmann01}
 }{}
}
\define@key{heuristics}{ad}[1]{
 \def\heuristics@ad{#1}
 \ifnumcomp{\heuristics@ad}{>}{0}{
  \addto{\heuristiclist}{\heuristicstr}{\ad}
  \addto{\heuristiccitelist}{\heuristiccitestr}{bonet2001planning}
 }{}
}
\define@key{heuristics}{hmax}[1]{
 \def\heuristics@hmax{#1}
 \ifnumcomp{\heuristics@hmax}{>}{0}{
  \addto{\heuristiclist}{\heuristicstr}{\hmax}
  \addto{\heuristiccitelist}{\heuristiccitestr}{bonet2001planning}
 }{}
}
\define@key{heuristics}{gc}[1]{
 \def\heuristics@gc{#1}
 \ifnumcomp{\heuristics@gc}{>}{0}{
  \addto{\heuristiclist}{\heuristicstr}{\gc}
  \addto{\heuristiccitelist}{\heuristiccitestr}{FikesHN72}
 }{}
}
\define@key{heuristics}{cea}[1]{
 \def\heuristics@cea{#1}
 \ifnumcomp{\heuristics@cea}{>}{0}{
  \addto{\heuristiclist}{\heuristicstr}{\ce}
  \addto{\heuristiccitelist}{\heuristiccitestr}{helmert2008unifying}
 }{}
}
\define@key{heuristics}{cg}[1]{
 \def\heuristics@cg{#1}
 \ifnumcomp{\heuristics@cg}{>}{0}{
  \addto{\heuristiclist}{\heuristicstr}{\cg}
  \addto{\heuristiccitelist}{\heuristiccitestr}{Helmert04}
 }{}
}

\define@key{heuristics}{simplified}[1]{\def\heuristics@simplified{#1}}

\define@key{heuristics}{relaxation}[1]{\def\heuristics@relaxation{#1}}

\define@key{heuristics}{perfect}[1]{\ifnumcomp{\heuristics@properties}{<}{#1}{\def\heuristics@properties{#1}}{}}
\define@key{heuristics}{admissible}[2]{\ifnumcomp{\heuristics@properties}{<}{#1}{\def\heuristics@properties{#1}}{}}
\define@key{heuristics}{inadmissible}[3]{\ifnumcomp{\heuristics@properties}{<}{#1}{\def\heuristics@properties{#1}}{}}
\define@key{heuristics}{perfectsat}[4]{\ifnumcomp{\heuristics@properties}{<}{#1}{\def\heuristics@properties{#1}}{}}
\define@key{heuristics}{tdom}[5]{\ifnumcomp{\heuristics@properties}{<}{#1}{\def\heuristics@properties{#1}}{}}

\define@key{heuristics}{expansion}[1]{\def\heuristics@expansion{#1}}

\NewDocumentCommand{\heuristics}{O{}}{
\def\heuristics@ff{0}
\def\heuristics@ad{0}
\def\heuristics@hmax{0}
\def\heuristics@gc{0}
\def\heuristics@cea{0}
\def\heuristics@cg{0}
\def\heuristics@relaxation{0}
\def\heuristics@simplified{0}
\def\heuristics@properties{0}
\def\heuristics@expansion{0}
\def\heuristiclist{}
\def\heuristiccitelist{}
\def\heuristicstr{}
\def\heuristiccitestr{}
\setkeys{heuristics}{#1}
\ifnumcomp{\heuristics@simplified}{>}{0}{
A domain-independent heuristic function $h(s)$
returns an estimate of the cumulative cost from a state $s$ to one of the goal states (states that satisfy $G$).
}{
Given a problem $\brackets{P,A,I,G}$ and a state $s$,
a domain-independent heuristic function $h(s, \brackets{P,A,I,G})$
returns an estimate of the cumulative cost from $s$ to one of the goal states (states that satisfy $G$),
typically through a symbolic, non-statistical means including problem relaxation and abstraction.
It is often abbreviated as $h(s)$ or $h(s,G)$.
}
\ifdefempty\heuristiclist{}{
Notable \lsota functions that appear in this paper includes
$\heuristicstr$ \citep{\heuristiccitestr}.
}
\ifnumcomp{\heuristics@properties}{<}{1}{}{
  Often, the true optimal cost from a state $s$ is called
  the \emph{perfect heuristics} $h^*(s)$ \citep{helmert2008good}.
  \ifnumcomp{\heuristics@properties}{<}{2}{}{
    \emph{Admissible} heuristics are those which never overestimate $h^*$,
    i.e., $\forall s; h(s)\leq h^*(s)$.
    Optimizing algorithms like \astar \citep{hart1968formal} are
    guaranteed to find the optimal solutions with such heuristics.
    \ifnumcomp{\heuristics@expansion}{<}{1}{}{
      Moreover, \astar is the optimal expansion algorithm, i,e.,
      expands the fewest nodes among all algorithms under the same admissible $h$.
    }
    \ifnumcomp{\heuristics@properties}{<}{3}{}{
      Otherwise they are called \emph{inadmissible} heuristics,
      and are typically combined with satisficing/agile algorithms like GBFS \citep{doran1966experiments,bonet2001planning}.
      \ifnumcomp{\heuristics@properties}{<}{4}{}{
        Furthermore, heuristics that preserve the same ordering as $h^*$ are called
        \emph{perfect satisficing heuristics} $h^\leq$ \citep{kuroiwa2022biased},
        i.e., $\forall s,t; h^\leq(s)\leq h^\leq(t)\then h^*(s)\leq h^*(t)$.
        \ifnumcomp{\heuristics@expansion}{<}{1}{}{
          GBFS is the optimal expansion algorithm under $h^\leq$.
        }
        \ifnumcomp{\heuristics@properties}{<}{5}{}{
          Given a monotonic \emph{inflation} function $t:\R^{0+}\to\R^{0+}$
          s.t. $\forall x; t(x)\geq x$ and $\forall x,y; x\geq y \then t(x)\geq t(y)$,
          heuristics that preserve the same ordering as $h^*$ when inflated are called
          \emph{$t$-dominating heuristics},
          i.e., $\forall s,t; t(h(s))\leq h(t)\then h^*(s)\leq h^*(t)$.
        }
      }
    }
  }
}

\if\heuristics@relaxation1
A significant class of heuristics is called delete relaxation heuristics,
which solve a relaxed problem which does not contain delete effects,
and then returns the cost of the solution of the relaxed problem as an output.
The cost of the optimal solution of a delete relaxed planning problem from a state $s$ is
denoted by $h^+(s)$, but this is too expensive to compute in practice (NP-complete) \citep{bylander1996}.
Therefore, practical heuristics typically try to obtain its further relaxations
that can be computed in polynomial time.
\fi

\ifnumcomp{\heuristics@hmax}{>}{1}{
Max heuristics $\hmax$ \citep{bonet2001planning} is recursively defined as follows:
\begin{align}
 \hmax(s,G) = \max_{p\in G}
 \left\{
  \begin{array}{l}
   0\ \text{if}\ p\in s.\ \text{Otherwise,}\\
   \min_{\braces{a\in A\mid p\in\adde(a)}} \\
    \quad \left[\cost(a)+\ad(s, \pre(a))\right].
  \end{array}
 \right.
\end{align}
}{}

\ifnumcomp{\heuristics@ad}{>}{1}{
Additive heuristics $\ad$ \citep{bonet2001planning} is recursively defined as follows:
\begin{align}
 \ad(s,G) = \sum_{p\in G}
 \left\{
  \begin{array}{l}
   0\ \text{if}\ p\in s.\ \text{Otherwise,}\\
   \min_{\braces{a\in A\mid p\in\adde(a)}} \\
    \quad \left[\cost(a)+\ad(s, \pre(a))\right].
  \end{array}
 \right.
\end{align}
}{}

\ifnumcomp{\heuristics@ff}{>}{1}{
FF heuristics $\ff$ \citep{hoffmann01} is defined based on another heuristics $h$, such as $h=\ad$, as a subprocedure.
For each proposition $p$,
the action $a$ that adds $p$ with the minimal $\cost(a)+h(s, \pre(a))$
is conceptually ``the cheapest action that achieves a subgoal $p$'',
called the \emph{cheapest achiever} / \emph{best supporter} $\text{bs}(p,s,h)$ of $p$.
Using this, $\ff$ is defined as the sum of actions in a relaxed plan $\Pi^+$ constructed as follows:
\begin{align}
 \ff(s,G,h) &= \sum_{a\in \Pi^+(s,G,h)} \cost(a)\\
 \Pi^+(s,G,h) &= \bigcup_{p\in G}
 \left\{
  \begin{array}{l}
   \emptyset\ \text{if}\ p\in s.\ \text{Otherwise,}\\
   \braces{a} \cup \Pi^+(s,\pre(a)) \\
   \qquad \text{where}\ a=\text{bs}(p,s,h).
  \end{array}
 \right.\\
 \text{bs}(p,s,h)&=\argmin_{\braces{a\in A\mid p\in \adde(a)}} \left[\cost(a)+h(s, \pre(a))\right].
\end{align}
\ifnumcomp{\heuristics@ff}{>}{2}{
  In practice, $\ff$ can be implemented in several ways, each producing different values
  due to the tie-breaking difference in the $\argmin$ in $\text{bs}(p,s,h)$.
  \citet{kuroiwa2019case} showed that Graphplan-based implementation yields the best planner performance
  due to the combination of low-level efficiency and heuristic accuracy.
}{}
}{}

\ifnumcomp{\heuristics@gc}{>}{1}{
Goal Count heuristics $\gc$ is a simple heuristic proposed in \citep{FikesHN72}
that counts the number of propositions that are not satisfied yet.
$\brackets{\text{condition}}$ is a cronecker's delta / indicator function that returns 1 when the condition is satisfied.
\begin{align}
 \gc(s,G) &= \sum_{p\in G} \dbrackets{p\not \in s}.
\end{align}
}{}
}

\makeatother

\iftoggle{dev}{
  \IfFileExists{\jobname.needpyg}{
    \usepackage[finalizecache,cachedir=.]{minted}
  }{
    \usepackage[cachedir=.]{minted}
  }
}{
  \usepackage[frozencache,cachedir=.]{minted}
}

\allowdisplaybreaks

\author{Masataro Asai}
\title{Expected-Case Behavior of Greedy Best First Search}

\affiliations {
MIT-IBM Computing Research Lab, IBM Research\\
masataro.asai@ibm.com
}

\begin{document}

\maketitle

\begin{abstract}
We theoretically analyze the expected search effort of Greedy Best First Search (GBFS)
measured by the number of state expansions,
under two (plus one) heuristic noise models (Gaussian vs. Lomax $\in$ Regularly Varying $\subseteq$ Heavy Tail) and
two state space models (tree vs. digraph).
Our analysis found that
the runtime scale is governed by a quantity named
the \emph{underestimation quantile} $q(t)=\Pr[h(u)<h(v)\mid\hs(u)=\hs(v)+t]$
for two nodes $u, v$ and a gap $t$,
which is unique to the tail distribution of each noise distribution.
Our result is summarized as follows:
For a tree-shaped search space with branching factor $b$ and solution depth $d$,
where heuristic $h(s)$ follows a Gaussian distribution with mean $\hs(s)$ and variance $\Var[h]$,
we derive a closed-form lower bound of expected runtime
$d\cdot\exp(\Omega(\sqrt{\Var[h]}\,(\ln b)^{\frac{3}{2}}))$.
In contrast, with the same mean and variance,
a Lomax distribution instead gives $d\cdot\exp(\Omega(\sqrt{\Var[h]}\, b^{1/\alpha}))$,
quantifying how the tail distribution governs the runtime.
We further show two more general results:
First,
we expand the Lomax result to
the general regularly varying distributions with tail index $\alpha$,
which is the smallest subclass of heavy-tailed distributions.
Second,
we extend the analyses above to directed graphs,
deriving a similar bound under the effective branching factor $\beff$.
\end{abstract}

\section{Introduction}
\label{sec:intro}

Greedy Best First Search \citep[GBFS]{doran1966experiments} has been
the core element of various modern agile and satisficing heuristic forward graph search algorithms, including
the width-based search \citep[BFWS]{lipovetzky2017bwfs},
randomized non-best-first algorithms \citep{imai2011novel,valenzano2014comparison,xie14type,Asai2017b,kuroiwa2022biased},
and the iterated search used by the LAMA planner \citep{richter2010joy,richter2011lama}.
Yet, compared to the core optimizing heuristic search algorithms
(e.g., \astar\citep{hart1968formal}, \idastar\citep{korf1993linear}),
theoretical work on agile search and GBFS has been relatively scarce.

Existing theoretical analysis on GBFS focused on
its probabilistic completeness \citep{Valenzano2016} and
its best/worst-case runtime \citep{heusner2018search,heusner2018best,heusner2017understanding}.
While the best/worst-case analyses and the completeness at the limit of infinite runtime are insightful,
they do not capture the \emph{typical} behavior that matters in practical applications.
This is especially important for GBFS whose runtime tends to be unpredictable due to its tiebreaking sensitivity.
Different tiebreaking rules make it explore different sets of exponentially large local minima,
thus it could cause a runtime difference of more than 100 times \citep{heusner2018best}.
Its effect is much larger than in \astar,
in which the tiebreaking rule affects only the last $f$-plateau \citep{asai2017tie}.

To grasp the \emph{typical}, i.e., expected runtime measured by the number of node expansions $T$,
we use proper mathematical tools that can quantitatively handle this inherent unpredictability:
the statistical theory.
The lack of such quantitative analyses has stalled the development of new inadmissible heuristics.
For example,
unlike in \astar,
where the dominance $\forall s; h_1(s)\le h_2(s)$ between two admissible heuristics $h_1,h_2$ guarantees that
$h_2$ expands fewer nodes than $h_1$,
inadmissible heuristics in GBFS lacked similar quantitative theoretical design criteria to optimize.
Due to the lack of such criteria,
existing inadmissible heuristics tend to
be empirically motivated,
or based on unfounded analogies from admissible heuristics.
However, naturally, things that worked in \astar don't necessarily work in GBFS.

We summarize our results as follows:
\begin{itemize}
 \item For a tree-shaped search space with branching factor $b$ and solution depth $d$,
       and a heuristic that follows a Gaussian distribution $\N(\hs(s), \sigma)$,
       $\E[T]\ge (d-1)\exp(\Omega(\sigma(\ln b)^{3/2}))$.
       (\refsec{sec:gaussian}).

 \item However $\sigma=\sqrt{\Var[h]}$ alone does not fully explain $\E[T]$ (\refsec{sec:lomax}).
       Using a $\lomax(\hs(s),\alpha,\lambda)$ distribution with the same mean and the variance,
       we get $\E[T]\ge(d-1)\exp(\Omega(\sqrt{\Var[h]}\,b^{1/\alpha}))$ (\refcorol{cor:lomax}).
       More generally, for any regularly varying noise with tail index $\alpha$,
       $\E[T]\ge(d-1)\exp(\Omega(b^{1/\alpha+o(1)}))$ (\refcorol{cor:rv-scale}).

 \item The tree assumption is inessential (\refsec{sec:digraph}).
       We prove a bound on directed graphs
       that generalizes above.

\end{itemize}

The mechanism behind all these models is the same:
First,
\gbfs cannot advance along the solution path before it has exhausted every reachable off-path state
which was made to look more promising than it actually is.
This characteristic is captured by the \emph{underestimation quantile} $q(t)$
which is defined solely by the tail distribution of the noise.
Next,
As \gbfs diverges away from the solution,
the expected number of new children that get expanded shrinks at a certain rate defined by $q(t)$,
and eventually become less than 1, i.e., their offsprings ``die off''.
This characteristic is captured by the depth $j$ from the point of divergence from the solution in the search tree,
in particular the depth $j=J$ such that $bq(J)=1$.
$J$ is the depth where the search away from the solution stops exploding:
$q(j)$ is the probability that a node $j$ steps away from the solution gets expanded,
thus $bq(j)$ is how many such children would be generated.

Our result gives conclusive theoretical evidence that good heuristics for GBFS are
not just those which have a small variance from $\hs$,
but those which have fewer large underestimations.
Future work includes designing a heuristic that optimizes $q(t)$;
for example, now we could theoretically analyze $q(t)$ of existing heuristics
(e.g., $\ff$ \citep{hoffmann01}, $\ce$ \citep{helmert2008cea}, etc.)
and improve them.

\paragraph{Declaration of LLM Usage.}
The theoretical analysis in this paper was
aided by the vast mathematical knowledge of Claude Sonnet/Opus 5.5.
We used it to explore
what can be formally proven in the direction we have in mind,
explore possible proof directions, and
writing a significant part of the initial proofs.
Our experience demonstrated a great potential usefullness of LLM-assisted proofs in heuristic search,
especially for those who are not familiar with hard statistical mathmatics
or are not interested in developing the proof by itself, but can verify the proof.
This is in line with the recent trend and breakthroughs in foundational mathematics
using LLM-based proof assistance combined with Lean \cite{}.

However, we note that the writing and proofs from the models often do not meet the quality necessary for publishing,
and it required significant steering and rewriting to make them comprehensible to the expected audience.
In particular,
those models often fail
to tell what is useful from what is not
in the overall narrative of the paper,
or
to critically analyze the assumptions they were given,
unless specifically prompted to do so.
Every proof in this paper was manually verified and rewritten for consistency.
We show most of the derivations of our theorems,
but some details as well as several general proof techniques which the audience would not be familiar with
are moved to the supplement due to space.
Those additional theorems/lemmas have numbers prefixed with S, such as ``Lemma S$n$''.

\section{Preliminary and Background}
\label{sec:background}

We denote a state space as a directed graph $\gG=(V,E)$;
every edge has cost $1$ (unit cost), with initial state $I\in V$ and goal state $G\in V$.
The task of agile heuristic graph search is to find a path from $I$ to $G$.
While heuristic search often assumes multiple goals, as in classical planning \citep{FikesHN72},
they can be compiled into a single goal by adding edges from every goal to a new auxiliary goal.
$\hs(s)$ denotes the shortest-path cost from $s$ to $G$.
$\hs(I)=d$ is the optimal solution cost, which we also call the solution depth.

A \emph{heuristic} is a function $h:V\to\R^{0+}$ estimating $\hs$.
$h$ is \emph{admissible} if $h(s)\le\hs(s)$ for every $s$, i.e.\ it never overestimates the true cost to go.
$\hs$ is also called the \emph{perfect heuristic}.
Similarly, $g^*(s)$ is the shortest path cost from $I$ to $s$, and
$g(s)$ denotes the best cost of the path from $I$ to $s$ found so far by a forward search algorithm.

\astar{}\citep{hart1968formal} is a heuristic forward search algorithm that maintains
a priority queue sorted in the increasing order by $f(s)=g(s)+h(s)$ value called OPEN and
a hash table for duplicate detection called CLOSE.
In each iteration,
it pops a node $u$ from OPEN,
return the solution if $u=G$,
discards it if $u\in$ CLOSE, and otherwise \emph{expand} it,
i.e.,
for each child $c$ ($(u,c)\in E$), if (case 1) $c\not\in$ CLOSE or (case 2)  $c$ gets a smaller $g(c)$,
it insert $c$ into OPEN, and remove $c$ from CLOSE in (case 2).
With an admissible $h$, \astar guarantees that its solution is optimal, and
with a \emph{consistent} $h$ ($\forall (u,v)\in E; h(u)\le c(u,v)+h(v)$) it is \emph{optimally efficient}:
no other algorithm that guarantees the solution optimality
and uses the same $h$ expands strictly fewer states on every problem.

Weighted \astar{} (WA*) trades this guarantee for speed,
sorting OPEN with $f_{w}(s)=g(s)+w\,h(s)$ for a weight $w\ge1$ \citep{pohl1970aij};
$w=1$ recovers \astar.
\gbfs \citep{doran1966experiments} is the limit $w\to\infty$: dividing by $w$,
the ranking induced by $f_{w}$ converges to the ranking induced by $h$ alone, thus
\gbfs expands the state in OPEN sorted by $h$, without accounting for $g$.
For the ease of analysis,
we analyze \gbfs without a popular search enhancement called \emph{early goal detection};
it terminates when it expands the goal (same as \astar), not when it sees it in the children.

\gbfs has relatively few known theoretical characteristics.
First, \gbfs's choice at every step depends only on the \emph{relative order} of $h$ among open states,
so it is invariant to any order preserving transformation of $h$:
for any strictly increasing $\varphi$, \gbfs with $h$ and with $\varphi\circ h$ expand the same states in the same order,
up to tiebreaking.
For example, it is invariant to affine rescaling and shift, $h'(s)=a\cdot h(s)+b$ for $a>0$.
Heuristics that produce the same order as $h^*$ does
are called \emph{perfect satisficing heuristics} \citep{kuroiwa2022biased},
and find a solution in $d$ steps.

Next, let $P(s)$ be the set of solution paths from $s$.
\gbfs is guaranteed to expand no states with heuristic values above
\emph{high-water mark} \citep{wilt2014speedy},
defined as $\hwm(s)=\min_{p\in P(s)}\max_{s'\in p}h(s')$.
This argument only shows that
\gbfs stays inside an exponentially large set $\{s\mid h(s)\le \hwm(I)\}$,
which is a severe overestimation of the actual search effort because
\gbfs can only expand the nodes that it has generated already.

The \emph{bench transition system} builds on $\hwm$ to
decompose every search of \gbfs into \emph{episodes}
bounded by \emph{progress states}
\citep{heusner2017understanding,heusner2018search,heusner2018best,heusner2019search}.
They analyzed the best/worst-case analysis using these notions,
but only concluded that computing the best/worst-case runtime is NP-complete.

\citet{Valenzano2016} showed that
\gbfs is not complete on infinite graphs in the case of misleading $h$
and that
any node selection rule that gives every open state on a solution path
some selection probability bounded below by a constant
makes it probabilistically complete,
then proposed a randomized algorithm called $\epsilon$-\gbfs.

\citet{kuroiwa2022biased} proposed \emph{$t$-dominance} to design exploration mechanisms such as softmin-type-$h$.
Given a function $t$ that satisfies $t(x)>x$,
a heuristic $h$ is \emph{$t$-dominated} if $t(h(s))<h(s')\then h^*(s)<h^*(s')$.
$t$ represents how far a heuristic can under-rank a node $s$ that is actually closer to the goal than $s'$.
It showed several theorems,
e.g., the node $u$ with $h(u)>\min_{v\in\text{OPEN}} t(h(v))$ can be safely pruned.
However, $t$ is only available in the post-hoc analysis.

Few studies analyze the expected runtime of heuristic graph search.
\citet{huyn1980probabilistic} analyzed \astar's expected runtime on a unit cost $m$-ary tree with a single goal at depth $N$ and
an admissible heuristic whose relative error is i.i.d. and bounded.
\citet{bylander1993average} discuss the expected runtime of blind breadth-first forward search in STRIPS
under delete-free assumption and other assumptions on the instance properties.
\citet{platnick2025restarting} compared the theoretical expected runtime bounds between
two uninformed search algorithms,
monte-carlo random walks (MRW) and breadth-first search,
for escaping a single uninformative heuristic region,
and analyzed how the goal density affects their bounds.

\subsection{Statistics of Heavy Tails}
\label{sec:tails}

This paper denotes the probability of an event $E$ as $\Pr[E]$.
For a non-negative random variable $X$ and a \emph{tail threshold} $x$, $\Pr[X>x]$ is called a \emph{survival probability} or
\emph{tail distribution}.
Several nested classes of distribution assign a tail distribution that decays unusually slowly as $x\to\infty$,
meaning that outlier events of large $X$ value happen more frequently than in an Exponential distribution.
$X$ is
\begin{itemize}
 \item \emph{heavy-tailed} if $\forall\lambda>0; \lim_{x\to\infty}e^{\lambda x}\Pr[X>x]=\infty$, i.e.,
         slower than any Exponential distribution $e^{-\lambda x}$ ;
 \item \emph{long-tailed} if $\forall a>0; \Pr[X>x+a]/\Pr[X>x]\to1$;
 \item \emph{subexponential} if $\Pr[X_{1}+X_{2}>x]/\Pr[X>x]\to2$ for \iid copies $X_{1},X_{2}$ of $X$,
       i.e., the tail of a sum is governed by their maximum rather than by their sum; and
 \item \emph{regularly varying (RV)} 
       if $\Pr[X>x]=x^{-\alpha}L(x)$ for $\alpha>0$ and a \emph{slowly varying} $L(x)$, i.e.\ $\forall c>0; \frac{L(cx)}{L(x)}\to 1$.
\end{itemize}
These classes form a hierarchy: $\text{heavy-tailed} \supset \text{long-tailed} \supset \text{subexponential} \supset \text{regularly varying}$.
A Gaussian distribution $\mathcal{N}(\mu,\sigma^{2})$ has density $\tfrac{1}{\sigma\sqrt{2\pi}}\exp(-\frac{(x-\mu)^{2}}{2\sigma^{2}})$, and
is outside this hierarchy (light-tailed) because its tail has $\Pr[X>x]\to \frac{1}{x\sqrt{2}}e^{-x^2/2}$, which
decays in rate $x^2$ that is faster than Exponential, which decays in $x$.
\emph{Fat-tailed} distribution, by contrast, is an informal, context-dependent notion
with no standard mathematical definition.
Depending on the literature,
it could be used synonymously with heavy-tail,
or as distributions with high kurtosis (which by itself does not imply heavy-tail defined above),
or as distributions with polynomially decaying tail (= special case of regularly varying).
Thus this paper avoids using this term.

\section{Frozen Gaussian Noise}
\label{sec:gaussian}

The goal of this paper is to theoretically characterize the statistical behavior of \gbfs under several heuristic noise models.
To enable this analysis, we adopt several simplifying assumptions and gradually relax them for more realistic scenarios.
The bottom line of this study is that we analyze \gbfs for agile graph search, thus unlike theoretical studies of \astar or
bounded optimal search (e.g. weighted \astar), we do not assume admissibility.
In addition, we assume $h$ is not order preserving, i.e., it carries \emph{error} that confuses the expansion.

\begin{defi}[Frozen heuristic noise]
\label{def:frozen}
Every state $s\ne G$ obtains a heuristic value $h(s)$ drawn once when the state space is initialized,
from a distribution that depends only on $\hs(s)$ and the search space, independently across states.
Once drawn, $h(s)$ returns the same value on every evaluation.
Given the PDF $f_{s}$ of $h(s)$, the distribution is
\emph{unbiased}, i.e., $\E[h(s)]=\hs(s)$,
\emph{symmetric} about $\hs(s)$, i.e., $f_{s}(\hs(s)+t)=f_{s}(\hs(s)-t)$,
\emph{goal aware}, i.e., $h(G)=0$, and
\emph{shift invariant}, i.e., for states $u,v$ and a gap $t$, $\hs(u)=\hs(v)+t \then f_{u}(x+t)=f_{v}(x)$,
so that the distribution of $h(u)-h(v)$ depends only on $t$.
\end{defi}

The unbiasedness does not lose generality
because GBFS is invariant to order-preserving transformations, i.e., a biased heuristic $\E[h(s)]=\hs(s)+b$ with a bias $b$
works just as well as an unbiased heuristic do.

Our main target of analysis is the expected number of expansions $\E[T]$ over this one draw on the whole state space.
Freezing creates genuine local minima for \gbfs to get stuck in;
otherwise, repeated draws on $h$ average the noise away and trivially recover $\hs$.

\subsection{Setup}

We first work in the following tree model, which is later relaxed to general graphs in \refsec{sec:digraph}.

\begin{model}[Tree with unit gradient]
\label{mod:M}
Assume a unit-cost undirected state space which forms a tree of branching factor $b$.
We instantiate \refdef{def:frozen} with a Gaussian error:
$h(s)\sim\mathcal{N}(\hs(s),\sigma^{2})$ for every $s\ne G$.
\end{model}

\begin{figure}[t]
\centering
\includegraphics[width=\linewidth]{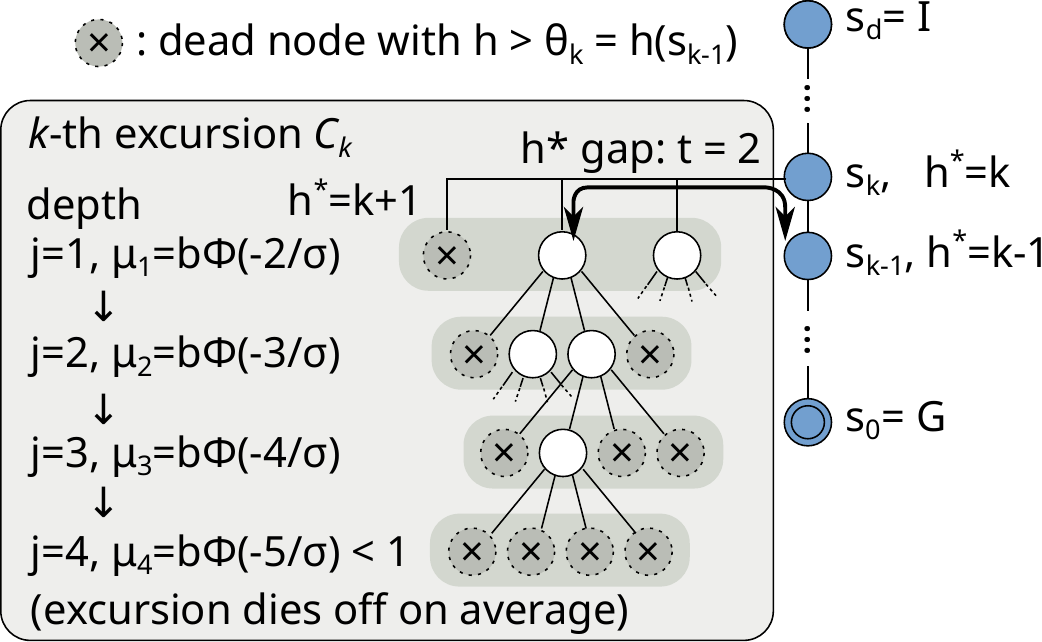}
\caption{
An example of \refmodel{mod:M} with $b=4$.
The solution path (blue) has one on-path successor per state.
Every other successor is off-path and increases $\hs$ by $1$, and they form a $b$-ary tree $C_k$.
White nodes have $h<\theta_k=h(s_{k-1})$, thus are expanded.
Dead nodes (gray with $\times$) have $h>\theta_k$.
As the tree goes deeper, the expected number $\mu_i$ of surviving children decreases,
and the excursion eventually dies off.
}
\label{fig:model-tree}
\label{fig:excursion}
\end{figure}

An immediate consequence of this tree model is that
it has a \emph{single} solution $p=(I=s_{d},\dots,s_{0}=G)$ of $d$ edges with $\hs(s_{k})=k$ which is also optimal.
Every other successor leads away from $G$,
so an \emph{off-path} state $s'\not\in p$ at depth $j$ below $s_{k}$ has $\hs(s')=k+j$ (\refig{fig:model-tree}).
There are no plateaus and no reconvergence of paths, either.

To aid the analysis, we first define a few concepts and quantities.
First, for two states $u,v$ with $\hs(u)=\hs(v)+t$ for a \emph{gap} $t\ge1$,
whose noise is drawn independently per \refdef{def:frozen}, define
the \emph{underestimation quantile} as
\begin{align}
  q(t) := \Pr[h(u)<h(v)\mid\hs(u)=\hs(v)+t]
  \label{eq:qdef}
\end{align}
for the probability that the state with the \emph{worse} true cost-to-go beats the \emph{better} one according to $h$.
As we reveal later, this quantity fundamentally governs the expected runtime of GBFS,
and it is also our way of characterizing heuristic errors in place of $t$-dominance by \citet{kuroiwa2022biased}.
Under the Gaussian model, $h(u)-h(v)$ is an independent sum of two $\mathcal N(0,\sigma^{2})$ noise terms shifted by $t$,
so $h(u)-h(v)\sim\mathcal N(t,2\sigma^{2})$, giving
\begin{align}
  q(t) = \Phi\!\left(\frac{-t}{\sqrt2\,\sigma}\right), \quad\text{for every }t\ge1.
  \label{eq:qgauss}
\end{align}

Next, we use the two-sided Gaussian tail (Mills ratio) bound of \reflemma{lem:mills}, which holds for every $x>0$:
\begin{align}
  \frac{\phi(x)}{x+1/x} \le \Phi(-x) \le \frac{\phi(x)}{x},
  \quad \phi(x):=\tfrac{1}{\sqrt{2\pi}}e^{-x^{2}/2}.
  \label{eq:mills}
\end{align}

Finally,
since \gbfs can only expand the nodes that it has generated before,
the worst-case upper bound on $T$ provided by $|\{s\mid h(s)\le \hwm(I)\}|$ is extremely loose.
Analyzing $T$ requires quantifying the \emph{excursions}, i.e.,
the states that are visited and are not on the path to the goal.
We call the set of off-path states expanded after expanding $s_{k}$ and before expanding $s_{k-1}$ the \emph{$k$-th excursion}.
\gbfs expands each of $s_{d},\dots,s_{1}$ once, and every off-path expansion falls in one of these $d$ excursions.

\subsection{Runtime Analysis}
\label{sec:gaussian-main}

Let $S_{k}$ be the number of off-path expansions in the $k$-th excursion.
Since every off-path expansion falls in one of these $d$ excursions,
total expansion is $T=d+\sum_{k=1}^{d}S_{k}$.

\begin{lemma}[Expected excursion size]
\label{lem:branching}
For every $k\ge2$,
\begin{align}
 \E[S_{k}] \;\ge\; \Bigl(1-\frac1b\Bigr)\sum_{j\ge1}\prod_{i=1}^{j} \mu_i, \qquad \mu_i := bq(i+1).
 \label{eq:ES}
\end{align}
\end{lemma}

\begin{proof}
\gbfs cannot select $s_{k-1}$ before it has expanded every off-path state $v$ below $s_{k}$ that
both falls below the threshold $\theta_{k}=h(s_{k-1})$ \emph{and} is reachable, i.e.,
every state $v'$ on its path from $v$ back to $s_{k}$ falls below $\theta_{k}$ too.
We excluded $k=1$ because $\theta_{1}=h(G)=0$ is deterministic.
Let $C_{k}$ be the set of these states, which is formally defined as follows:
For an off-path state $v$ at depth $j$ below $s_{k}$, let $v_{1},\ldots,v_{j}=v$ be the path from $s_{k}$ to $v$.
Then $C_{k} = \braces{v \mid \forall i\in 1..j; h(v_{i})<\theta_{k}}$.
Note that \gbfs may also expand, in the same excursion, states that earlier excursions left open, so $S_{k}\ge|C_{k}|$.
Therefore, assuming an indicator function ($\1[\text{true}]=1$, $\1[\text{false}]=0$),
\begin{align}
 \E[S_{k}] \ge \E[|C_{k}|]
 &= \E\Bigl[\sum_{v}\mathbf{1}[v\in C_{k}]\Bigr]
 = \sum_{v}\E\bigl[\mathbf{1}[v\in C_{k}]\bigr]\notag\\
 &= \sum_{v}\Pr[v\in C_{k}].\label{eq:lemma-linearity}
\end{align}

States in the path $v_{1},\ldots,v_{j}$ have noise that is independent of each other and of $\theta_{k}$.
So the event that the whole path lies below a given $\theta_{k}$ has probability $\prod_{i=1}^{j}g_{i}(\theta_{k})$, where
$g_{i}(\theta):=\Pr[h(v_{i})<\theta\mid\theta]$.
This $g_{i}$ is non-decreasing in $\theta$ (a larger threshold is easier to beat).
Therefore, by \reflemma{lem:chebyshev} (the Chebyshev correlation inequality) applied with $Z=\theta_{k}$,
\begin{align*}
 \Pr[v\in C_{k}]
 &= \E_{\theta_{k}}\!\left[\prod_{i=1}^{j} g_{i}(\theta_{k})\right]
 \ge \prod_{i=1}^{j}\E_{\theta_{k}}[g_{i}(\theta_{k})].
\end{align*}
$\E_{\theta_{k}}[g_{i}(\theta_{k})]=\E_{\theta_k}[\Pr[h(v_{i})<\theta_{k}\mid \theta_k]]=\Pr[h(v_{i})<\theta_{k}]=q(i+1)$ by \refeq{eq:qdef}.
Next,
$s_{k}$ has $b-1$ off-path successors and every off-path state has $b$ successors, so there are $(b-1)b^{j-1}$ states at depth $j$.
Grouping the states by depth $j\ge1$,
\begin{align*}
 \text{(\refeq{eq:lemma-linearity})}
 &\ge \sum_{j\ge1} (b-1)b^{j-1}\prod_{i=1}^{j}q(i+1)
 = \Bigl(1-\frac1b\Bigr)\sum_{j\ge1}\prod_{i=1}^{j}\mu_{i}.
\end{align*}
\end{proof}

Note that in this proof, we did not use any of the Gaussian assumption
and only relied on the tree assumption and GBFS's node expansion rule,
which later allows us to expand our model to distributions other than Gaussian.

\begin{theo}[Main result: Runtime under Gaussian noise]
\label{thm:gaussian-main}
In \refmodel{mod:M}, let $L:=\ln b$, and assume $b\ge8$ (so $L\ge2$) and $\sigma\sqrt{L}\ge1$.
Then the number of expansions $T$ satisfies
\begin{align}
  \E[T] \;&\ge\; (d-1)\exp\!\left((1-\varepsilon_{b})\,\frac{4\sigma L^{3/2}}{3}-4L-\sqrt{2L}\right), \notag \\
  \varepsilon_{b} \;&:=\; \frac{3\bigl(\tfrac12\ln(2\pi)+\ln(1+2L)+1\bigr)}{2L}. \label{eq:main}
\end{align}
\end{theo}

$\varepsilon_{b}$ is a function of $b$ alone, $\varepsilon_{b}\to0$ as $b\to\infty$, and $\varepsilon_b < 1$ once $b\ge e^{7}$.
For such $b$, the exponent in \refeq{eq:main} grows linearly in $\sigma$, so $\E[T]\ge (d-1)\, b^{\Omega(\sigma)}$.

\begin{proof}
By \refeq{eq:qgauss}, $\mu_{i}=b\,\Phi(-x_{i})$ with $x_{i}:=\frac{i+1}{\sqrt{2}\sigma}$.
By \reflemma{lem:branching} and because a sum of non-negative terms is at least any one of them,
we choose an arbitrary $j=J$ and
\begin{align*}
 \E[S_{k}]
 \ge \Bigl(1-\frac1b\Bigr)\sum_{j\ge1}\prod_{i=1}^{j}\mu_{i}
 \ge \Bigl(1-\frac1b\Bigr) \prod_{i=1}^{J}\mu_{i}.
\end{align*}
For a tighter bound,
we prefer $J$ that makes $\prod_{i=1}^{j}\mu_{i}$ large,
but $J$ does not have to be the exact maximizer $J^*=\argmax_j \prod_{i=1}^{j}\mu_{i}$.
Next, bounding $\ln\prod_{i=1}^{J}\mu_{i}$ from below:
\begin{align}
 \ln\prod_{i=1}^{J}\mu_{i}
 &= \sum_{i=1}^{J} \Bigl(L + \ln \Phi(-x_i)\Bigr)
 \label{eq:thm3-derive}
\end{align}
Using the left half of the Mills ratio bound (\refeq{eq:mills}),
\begin{align*}
  \ln\Phi(-x) \;\ge\; -\frac{x^{2}}{2}-\ln\sqrt{2\pi}-\ln\frac{x^2+1}{x}.
\end{align*}
Continuing \refeq{eq:thm3-derive},
\begin{align}
 \text{\refeq{eq:thm3-derive}}
 &\ge
 \underbrace{JL -\sum_{i=1}^{J}\frac{x_{i}^{2}}{2}}_{f(J)}
 \underbrace{-\sum_{i=1}^{J}\ln\sqrt{2\pi}\frac{x_{i}^2+1}{x_{i}}}_{g(J)}.
 \label{eq:mainthree}
\end{align}
Since $J$ does not have to be the exact maximizer $J^*$,
we choose it arbitrarily as the maximizer of the first two terms $f(J)$.
The increment of $f(j)$ is
\begin{align*}
  f(j)-f(j-1) \;=\; L-\frac{(j+1)^{2}}{4\sigma^{2}},
\end{align*}
which is decreasing in $j$, and is non-negative iff $j+1\le2\sigma\sqrt{L}$.
Thus $f$ increases up to the largest integer $j$ with $j+1\le2\sigma\sqrt{L}$, and decreases afterwards.
That is, $f$ is maximized at $J=\lfloor 2\sigma\sqrt{L}\rfloor-1$,
and $J\ge1$ because $\sigma\sqrt{L}\ge1$.
We then bound each term in \refeq{eq:mainthree} at $j=J$, and combine the results.
The full proof is in the supplement, \refsec{app:gaussian}.
\end{proof}

The crucial result of this section is that
\reflemma{lem:branching} holds regardless of the noise model (Gaussian or any other noise),
and that $\mu_i$ depends only on $b$ and the underestimation quantile $q(i+1)$,
which in turn depends only on the tail distribution of the noise model.
$\mu_i$ is the expected number of children expanded at an off-path node at depth $i$ from $s_k$.
It monotonically decreases with $i$, and eventually $\mu_i<1$, i.e., the offspring ``dies off''.
This means that the rate at which $\mu_i$ decreases, which is governed by the tail size,
is critical to the exponential behavior of \gbfs.
If the noise has a larger tail,
$\mu_i$ decreases slower and increases the size of local minima exponentially.
This is our theoretical answer to the empirical finding of \citet{cohen2017problem,cohen2018local}
under our assumptions.
To demonstrate its significance, the next section analyzes the same \refmodel{mod:M}
under a different distributional assumption on the noise.

\section{Regularly Varying Noise}
\label{sec:lomax}

Gaussian's $\sigma$ fixes both the variance and the shape of the tail at once,
and so the analysis alone cannot tell which of the two drives the runtime.
To separate them, this section keeps the tree assumption, the properties of its noise
(unbiased, continuous, and shift invariant, i.e., $h(s)-\hs(s)$ does not depend on $s$),
and its variance $\Var[h]$, and replaces only the tail.
We first treat a general class of regularly varying tails,
and then take the Lomax distribution as a concrete example.

\begin{model}[Regularly varying noise]
\label{mod:rv}
As \refmodel{mod:M}, except that $h(s)\sim\mathrm{RV}(\hs(s),\alpha,\lambda,L)$ independently for every $s\ne G$.
Here $\mathrm{RV}(\mu,\alpha,\lambda,L)$ denotes the continuous distribution symmetric about $\mu$ with
$\Pr[h(s)>\mu+x]=\bar F(x):=\bar F_{0}(x/\lambda)$ for every $x\ge0$, where $\bar F_{0}$ is continuous and strictly decreasing with $\bar F_{0}(0)=\tfrac12$, and
$\bar F_{0}(z)=z^{-\alpha}L(z)$ for $\alpha>2$ and a slowly varying $L$.
\end{model}

Other members of regularly varying distributions change $L$ alone,
for example $L(z)\propto(\ln z)^{\beta}$, which keeps the tail index $\alpha$ and therefore the polynomial rate of decay.
As before, $h$ is an unbiased estimator of $\hs$ by symmetry,
and $\Var[h]=\lambda^{2}\Var_{0}$ is finite because $\alpha>2$, where $\Var_{0}$ is the variance at $\lambda=1$.
Hence, for a fixed $\bar F_{0}$, fixing $\Var[h]$ fixes $\lambda$.

\begin{lemma}[Two sample tail, general]
\label{lem:rvq}
Under \refmodel{mod:rv}, for every $t\ge1$, $\tfrac12\bar F(t)\le q(t)\le2\bar F(t/2)$.
\end{lemma}

\begin{proof}
Assume $\hs(u)=\hs(v)+t\ge\hs(v)$.
For the lower bound,
$h(u)<h(v) \Leftarrow (h(u)<\hs(v)) \land (h(v)\ge\hs(v))$, therefore
$\Pr[h(u)<h(v)] \ge \Pr[(h(u)<\hs(v)) \land (h(v)\ge\hs(v))] = \Pr[h(u)<\hs(v)]\cdot \Pr[h(v)\ge\hs(v)] = \bar F(t)\cdot\tfrac12$.
For the upper bound,
$h(u)<h(v) \Rightarrow (h(u)<\hs(u)-t/2) \lor (h(v)>\hs(v)+t/2)$ (proof by contraposition), and
the union bound (\reflemma{lem:union}) gives $2\bar F(t/2)$.
\end{proof}

Let $\varphi(x):=-\ln\bar F(x)$, which is increasing, and
let $J:=\bar F^{-1}(2/b)=\lambda\bar F_{0}^{-1}(2/b)$.
This is where
the lower bound of the average number of offspring crosses 1,
i.e., $bq(J) \ge b\cdot \frac 12\bar F(J)=1$ using \reflemma{lem:rvq},
and $\mu_i = bq(i+1) \ge \frac b2\bar F(i+1)>1$ if $i+1<J$.

\begin{theo}
\label{thm:rv}
In \refmodel{mod:rv}, let $b>4$, $\ell:=\ln(b/2)$, and $J\ge3$.
The expected number of expansions $\E[T]$ has a lower bound
\begin{align}
 (d-1)\exp\Bigl(J\ell-\int_{0}^{J}\varphi(u)du-\ln\frac{b^4}{8(b-1)}\Bigr).
 \label{eq:rv-exact}
\end{align}
\end{theo}

\begin{proof}
Fix $k\ge2$ and let $j:=\lfloor J\rfloor-2\ge1$.
By \reflemma{lem:rvq}, $\mu_{i}=bq(i+1)\ge\frac b2\bar F(i+1)$,
so $\ln\prod_{i=1}^{j}\mu_{i}\ge j\ell-\sum_{m=2}^{j+1}\varphi(m)$.
Since $\varphi$ is increasing and non-negative, and $j+2=\lfloor J\rfloor\le J$,
$\sum_{m=2}^{j+1}\varphi(m)\le\int_{2}^{j+2}\varphi(u)du\le\int_{0}^{J}\varphi(u)du$.
Also $j\ge J-3$ and $\ell>0$ because $b>4$, thus $j\ell\ge(J-3)\ell=J\ell-\ln\frac{b^3}{8}$.
Hence $\ln\prod_{i=1}^{j}\mu_{i}\ge J\ell-\int_{0}^{J}\varphi(u)du-\ln\frac{b^3}{8}$.
\reflemma{lem:branching} gives $\E[S_{k}]\ge(1-1/b)\prod_{i=1}^{j}\mu_{i}$ for every $k\ge2$, and
$\E[T]\ge\sum_{k=2}^{d}\E[S_{k}]$.
\end{proof}

\begin{corollary}
\label{cor:rv-scale}
\refeq{eq:rv-exact} $=(d-1)\exp(\sqrt{\Var[h]}\Theta(b^{1/\alpha+o(1)}))$.
\end{corollary}

\begin{proof}
Let \refeq{eq:rv-exact} $=(d-1)\exp(E_{b})$.
Since $J\ell=J\varphi(J)$,
\begin{align*}
 E_{b}
 &=\int_{0}^{J}\ln\frac{\bar F(u)}{\bar F(J)}du-\ln\frac{b^4}{8(b-1)}
 .
\end{align*}
Let $I_b$ be the integral in it. Then
\begin{align*}
 I_{b}
 &=\int_{0}^{J}                                  \ln\frac{\bar F(u)}{\bar F(J)}du
 \hspace{-1em}
 &&=\int_{0}^{J}                                 \ln\frac{\bar F_0(u/\lambda)}{\bar F_0(\frac{J}{\lambda})}du
 \\&=\int_{0}^{\frac{J}{\lambda}}                \ln\frac{\bar F_0(z)}{\bar F_0(\frac{J}{\lambda})}(\lambda dz)
 \hspace{-1em}
 &&=\lambda\int_{0}^{z_b}\ln\frac{\bar F_0(z)}{\bar F_0(z_b)}dz,
\end{align*}
where $z_{b}:=J/\lambda=\bar F_{0}^{-1}(2/b)$.

Next, we show $z_{b}=b^{1/\alpha+o(1)}$.
Since $\bar F_{0}$ is positive, continuous and strictly decreasing, $b\to\infty\iff\bar F_{0}(z_{b})=2/b\to0\iff z_{b}\to\infty$.
Since $\bar F_{0}(z_{b})=z_{b}^{-\alpha}L(z_{b})$,
\begin{align*}
 \ln\frac b2&=-\ln\bar F_{0}(z_{b})
 =\ln z_{b}^{\alpha}-\ln L(z_{b})
 =\ln z_{b}^{\alpha+o(1)}.
\end{align*}
The last step uses $\ln L(x)=x^{o(1)}$ for any slowly varying $L$ (\reflemma{lem:slowlog}).
Thus
$b=z_{b}^{\alpha+o(1)}$, i.e., $z_{b}=b^{1/\alpha+o(1)}$.

Next,
let
$\psi_{b}(z):=\ln\frac{\bar F_{0}(z)}{\bar F_{0}(z_{b})}$.
$\psi_{b}$ is decreasing because $\bar F_{0}$ is decreasing.
Also, $\psi_{b}$ is non-negative on $[0,z_{b})$
because it is decreasing and $\psi_{b}(z_b)=\ln\frac{\bar F_0(z_b)}{\bar F_0(z_b)}=\ln 1 = 0$.

Using this, we show that the upper bound of $I_{b}$ matches its lower bound and it is $b^{1/\alpha+o(1)}$.
For the upper bound,
$\psi_{b}(z)\le\psi_{b}(0)=\ln\frac{\bar F_{0}(0)}{\bar F_{0}(z_{b})}=\ln\frac b4$,
thus $I_{b}\le z_{b}\ln\frac b4$, which is $b^{1/\alpha+o(1)}$.
For the lower bound,
restrict the integral to $[0,z_{b}/2]$ because $\psi_{b}$ is non-negative.
Next, $\psi_{b}(z)\ge\psi_{b}(z_{b}/2)$ on this range because $\psi_{b}$ is decreasing.
Thus
\begin{align*}
 I_{b}
 &\ge \int_{0}^{z_{b}/2}\hspace{-10pt}\psi_{b}(z)dz
 \ge \int_{0}^{z_{b}/2}\hspace{-10pt}\psi_{b}\parens{\frac{z_{b}}{2}}dz
 = \frac{z_{b}}{2}\ln\frac{\bar F_{0}(z_{b}/2)}{\bar F_{0}(z_{b})}.
\end{align*}
Since $\bar F_{0}$ is regularly varying, $\bar F_{0}(z_{b}/2)/\bar F_{0}(z_{b})\to2^{\alpha}$,
thus the right hand side is $(\frac{\alpha\ln2}{2}+o(1))z_{b}=b^{1/\alpha+o(1)}$.
Since the lower and the upper bound matches, $I_{b}=b^{1/\alpha+o(1)}$.

Finally, terms of $E_{b}$ other than $I_b$ are $O(\ln b)=b^{o(1)}$.
Also, $\lambda=\sqrt{\frac{\Var[h]}{\Var_{0}}}$ because $\Var[h]=\lambda^2\Var_{0}$.
Thus $E_{b}=\sqrt{\Var[h]}\,\Theta(b^{1/\alpha+o(1)})$.
\end{proof}

\subsection{Example: Symmetric Lomax Noise}

We analyze a special case of $\bar F_{0}(z)=\frac12(1+z)^{-\alpha}$.

\begin{model}
\label{mod:lomax}
\refmodel{mod:M} with $h(s)\sim\symlomax(\hs(s),\alpha,\lambda)$ independently for every $s\ne G$.
Here $\symlomax(\mu,\alpha,\lambda)$ with location $\mu$, tail index $\alpha>2$ and scale $\lambda>0$ has density
\begin{align}
  f(x) = \frac{\alpha}{2\lambda}\Bigl(1+\frac{|x-\mu|}{\lambda}\Bigr)^{-\alpha-1}.
  \label{eq:lomaxpdf}
\end{align}
\end{model}

This density is that of a Lomax (Pareto type II) distribution but mirrored around $\mu$.
It is symmetric about $\mu$, so $\E[h(s)]=\hs(s)$ and $h$ remains an unbiased estimator of $\hs$.
Its variance is $\Var[h]=\frac{2\lambda^{2}}{(\alpha-1)(\alpha-2)}$, which is finite because $\alpha>2$.
Its tail distribution is $\Pr[h(s)>\mu+x]=\tfrac12(1+x/\lambda)^{-\alpha}$ for $x\ge0$,
which is regularly varying.

\begin{corollary}
\label{cor:lomax}
In \refmodel{mod:lomax}, assume $b>4$.
Then $J=\lambda\bigl((b/4)^{1/\alpha}-1\bigr)=\sqrt{\Var[h]}\,\Theta(b^{1/\alpha})$.
Moreover, if $J\ge3$ then $E_{b}=\sqrt{\Var[h]}\,\Theta(b^{1/\alpha})$.
The explicit form of $E_{b}$ and the proofs are in the supplement \refsec{app:lomax}.
\end{corollary}

Thus, in both the Lomax and the Gaussian models,
the leading term of $E_b$ is linear in $\sqrt{\Var[h]}$ ($=\sigma$ in the Gaussian model).
The difference lies in the dependence on $b$:
the Gaussian exponent has the coefficient $\frac43(\ln b)^{3/2}$ on $\sigma$, whereas here the coefficient is proportional to $b^{1/\alpha}$.
Also, the depth $J$ where the offspring mean $\mu_{i}$ falls below $1$ is
about $\lambda(b/4)^{1/\alpha}$ (polynomial in $b$),
against $\sigma\sqrt{2\ln b}$ (logarithmic in $b$) for the Gaussian.
Thus,
\gbfs with $\mathrm{RV}$ or $\symlomax$ noise explores much deeper excursions than with Gaussian noise
even if they have the same variance.
Therefore
the tail distribution and the underestimation quantile $q(t)$
are the key elements that determine the runtime.

\section{General Directed State Spaces}
\label{sec:digraph}

We next generalize the tree results to unit-cost digraphs.

\begin{model}[General directed state space]
\label{mod:G}
Assume a directed graph with unit-cost edges whose out-degree is at most $b\ge2$ and $d:=\hs(I)\ge2$.
$h$ assumes \refdef{def:frozen}
as well as
\textbf{(A1)} the noise tail $\bar F(x):=\Pr[h(s)-\hs(s)>x]$ satisfies the following:
there exist $A,\gamma>0$ such that
for any $\varepsilon>0$
there is $x_{\varepsilon}$
with $\bar F(x)\ge\exp(-(1+\varepsilon)Ax^{\gamma})$ for all $x\ge x_{\varepsilon}$.
\end{model}

Assumption \textbf{(A1)} defines a class of distribution
that covers both the Gaussan distribution ($\gamma=2$, $A=\frac{1}{2\sigma^{2}}$)
and any regularly varying distributions ($\gamma,A>0$ exists).
The proof that \textbf{(A1)} covers them is in the supplement \reflemma{lem:a1-examples}.

The tree analysis used the states $s_{k}$ of the unique and optimal solution $p$ as checkpoints that \gbfs must expand,
while a digraph has many possibly suboptimal solutions.
Assuming that \gbfs returns a particular solution $p$ makes the analysis invalid
because \emph{$p$ depends on the noise $h$ itself}: Running GBFS with a different noise draw would not return $p$.
Assuming a specific $p$ is same as making $h$ give other solutions higher values,
which reduces the size of the excursions and thus underestimates the search effort.
We therefore avoid conditioning on $p$, or more generally on the expansion order determined by $h$.
We instead derive a bound that is independent from the noise draw using \emph{anchors}.

\begin{defi}
\label{def:levels}
For $0\le k\le d$, let an \emph{anchor} $a_{k}$ be the first state that \gbfs expands among the states $s$ with $\hs(s)\le k$.
The $k$-th \emph{excursion} is a set of states that \gbfs expands after $a_{k}$ and before $a_{k-1}$.
Let \emph{exits} $E_{k}$ be the set of all states $v$ with $\hs(v)=k-1$ that
are reachable from $I$ only through states $u$ such that $\hs(u)\ge k$.
Let $M:=\max_{1\le k\le d}|E_{k}|$ and assume $M$ is finite.
\end{defi}

$a_{d}=I$, $a_0=G$, and $a_{k}$ exists for every $k$ because $\hs$ can decrease by at most 1 at a time.
Exits $E_{k}$ contain states $v$ that \gbfs could see $\hs(v)=k-1$ for the first time,
and $M$ is the maximum number of routes between consecutive $\hs$.
In the tree models, $a_{k}=s_{k}$ and $E_{k}=\{s_{k-1}\}$, thus $M=1$.
Importantly,
each $a_k$ except $I, G$ is a random variable that depends on the expansion order,
while $E_k$ and $M$ do not.
We next discuss properties of $a_k$ and $E_k$.

\begin{lemma}
\label{lem:levels}
(i) $\hs(a_{k})=k$ for $1\le k\le d$.
For $2\le k\le d$,
(ii) $a_{k}$ expands before $a_{k-1}$,
(iii) $a_{k-1}\in E_{k}$,
(iv) no state $v$ with $\hs(v)\le k-1$ is generated before $a_{k}$ expands, and
(v) for every path $(a_{k}=v_{0},v_{1},\ldots,v_{j})$ with $h(v_{i})<h(a_{k-1})$ for every $i\ge1$,
\gbfs expands every $v_{i}$ before $a_{k-1}$.
(The proofs are in the supplement \refsec{app:digraph-proofs}.)
\end{lemma}

\reflemma{lem:levels} (ii) shows that the excursions are disjoint.
\reflemma{lem:levels} (v) replaces the argument that
\gbfs cannot select $s_{k-1}$ before exhausting the states below the threshold.
The crucial difference from the tree model is that now
$h(a_{k-1})$ depends on $a_{k-1}$, thus on the expansion order, which should not happen.
To fix this, we bound it from below: 
\begin{align*}
 \theta_{k}:=\min_{a\in E_{k}}h(a)\;\le\;h(a_{k-1}),
\end{align*}

Also, for any states $w,u_{1},\ldots,u_{M}$, let $q_M(t)$ be
\begin{align}
 \Pr[h(w)<\min_{i}h(u_{i})\mid\forall i;\hs(w)=\hs(u_{i})+t]
 \label{eq:qM}
\end{align}
to replace $q(t)$.
This value
does not depend on the choice of $w,u_{1},\ldots,u_{M}$
due to
the condition $\forall i;\hs(w)=\hs(u_{i})+t$.
$q_{M}(t)$ monotonically decreases in $M$ and $t$.

Next,
let $F_{k}$ be the states generated before expanding $a_{k}$ (which includes $a_k$),
$H_{k}$ be the subgraph induced by $a_{k}$ and the states reachable from $a_{k}$ through
nodes $\{v\notin F_{k}\mid k\le\hs(v)<\infty\}$,
$T_{k}$ be a breadth first spanning tree of $H_{k}$ rooted at $a_{k}$,
$D_{k}(j)$ be the set of states at depth $j$ of $T_{k}$, and
$N_{k}(j):=|D_{k}(j)|$.
Note that
$a_{k}$,
$H_{k}$,
$T_{k}$,
$D_{k}(j)$, and
$N_{k}(j)$ depend only on $F_{k}$ and their $h$ values.
Below, conditioning on $F_{k}$ imply conditioning these $h$ values.
In the tree models, $H_{k}$ is the subtree of off-path states below $s_{k}$.

For $2\le k\le d$,
let $C_{k}$ be the set of states $v\in H_{k}\setminus\{a_{k}\}$ whose $T_{k}$ path $(a_{k}=v_{0},v_{1},\ldots,v_{j}=v)$
satisfies $h(v_{i})<\theta_{k}$ for every $i\ge1$.
$C_k$ is a subset of the $k$-th excursion
because \gbfs may expand some open states in $F_k$ after $a_k$.

For $v\in H_{k}$,
define the \emph{gradient} $\Delta_k(v):=\hs(v)-\hs(a_{k})=\hs(v)-k\ge0$,
which plays the role that depth $j$ played on the tree.
We measure how steeply $\hs$ rises along the paths on $T_{k}$ by
the \emph{steepest average gradient} $\gbar_{j,k}:=\max_{v\in D_{k}(j)}\frac{\Delta_k(v)}{j}$.
In the tree models, $\Delta_k(v)=j$ for $v\in D_{k}(j)$, thus $\gbar_{j,k}=1$.

\begin{theo}[Expected excursion size]
 \begin{align}
  \E\bigl[|C_{k}|\bigm|F_{k}\bigr] &\;\ge\; \sum_{j\ge1}\sum_{v\in D_{k}(j)}\prod_{i=1}^{j} q_{M}(\Delta_k(v_{i})+1) \label{eq:brw1}\\
  &\;\ge\; \sum_{j\ge1} N_{k}(j)\prod_{i=1}^{j}q_{M}(\gbar_{i,k}\,i+1). \label{eq:brw}
 \end{align}
 \label{thm:brw}
\end{theo}
\begin{proof}
We use the \emph{principle of deferred decisions},
a popular technique in the analysis of randomized algorithms,
to disentangle the effect of $h$ between excursions.

$F_{k}$, $H_{k}\setminus\{a_{k}\}$, and $E_{k}$ are mutually disjoint because
$H_{k}\setminus\{a_{k}\}$ excludes $F_{k}$ by definition,
$E_{k}$ is not generated before expanding $a_{k}$ by \reflemma{lem:levels} (iv),
and $H_{k}$ and $E_{k}$ have $\hs\ge k$ and $\hs=k-1$, respectively.
Since they are disjoint and $h$ is independent across states,
conditioning on $F_{k}$'s $h$-values
does not condition $h$-values of $H_{k}\setminus\{a_{k}\}$ and $E_{k}$.

Fix $v\in D_{k}(j)$ and its $T_k$ path $(a_{k}=v_{0},\ldots,v_{j}=v)$.
Given $F_{k}$ and $\theta_{k}$,
the events $h(v_{i})<\theta_{k}$ for $0\le i\le j$ are independent
with probability $\Pr[h(v_{i})<\theta_k\mid \theta_k,F_k]$,
which is non-decreasing in $\theta_k$.
By \reflemma{lem:chebyshev},
\begin{align*}
 &\Pr[v\in C_{k}\mid F_{k}]
 =   \E_{\theta_k}\brackets{\prod_{i=1}^{j}\Pr\bigl[h(v_{i})<\theta_{k}\mid F_{k},\theta_k\bigr]}\\
 &\ge
 \prod_{i=1}^{j}\E_{\theta_k}\brackets{\Pr\bigl[\ldots\bigm|F_{k},\theta_k\bigr]}
 =
 \prod_{i=1}^{j}\Pr\bigl[h(v_{i})<\theta_{k}\bigm|F_{k}\bigr].
\end{align*}
Since $F_{k}$, $H_{k}\setminus\{a_{k}\}$, and $E_{k}$ are disjoint,
neither $h(v_{i})$ ($v_i \in H_{k}\setminus\{a_{k}\}, 1\le i\le j$)
or $\theta_{k}=\min_{u \in E_k} h(u)$
depends on $h$ in $F_k$,
thus $\Pr\bigl[h(v_{i})<\theta_{k}\bigm|F_{k}\bigr]=\Pr\bigl[h(v_{i})<\theta_{k}\bigr]$.

Finally, for any $a\in E_k$,
the gap in $\hs$ between $v_i$ and $a$ is $\hs(v_i)-\hs(a)=\hs(v)-(k-1)=\Delta_k(v)+1$,
which is constant across $a$.
This satisfies the condition in \refeq{eq:qM} with
$t=\Delta_k(v)+1$ and $E_k=\braces{u_{1},\ldots,u_{|E_k|}}$.
Therefore,
\begin{align*}
  \Pr[v\in C_{k}]
  &\ge \prod_{i=1}^{j}\Pr\bigl[h(v_{i})<\theta_{k}\bigr]
  =   \prod_{i=1}^{j}q_{|E_k|}(\Delta_k(v_i)+1)\\
  &\ge \prod_{i=1}^{j}q_{M}(\Delta_k(v_i)+1) \quad (\because |E_{k}|\le M).
\end{align*}
Summing over $v\in D_{k}(j)$ and $j\ge1$ shows \refeq{eq:brw1}.
For \refeq{eq:brw},
$\Delta_k(v_{i})+1\le\gbar_{i,k}i+1$, and $q_{M}$ is non-increasing.
\end{proof}

\begin{defi}
Under $j\to\infty$,
let \emph{effective branching factor} be $\lim_{j} N_{k}(j)^{1/j}$
and
\emph{effective steepest average gradient} be $\sup_{j}\gbar_{j,k}$.
Assume they converge to \textbf{(A2)} $\beff<b$
and
\textbf{(A3)} $\gbar>0$, respectively,
both uniformly in all $k$ and $F_{k}$.
\end{defi}

\begin{lemma}
\label{lem:qM}
Under \textbf{(A1)},
for any $\varepsilon>0$ there exists $t_{\varepsilon}$ such that
$q_{M}(t+1)\ge\exp(-(1+\varepsilon)At^{\gamma})$ for all $t\ge t_{\varepsilon}$.
\end{lemma}

\begin{lemma}
\label{thm:node-condition}
Under \textbf{(A2)},
for any $\varepsilon>0$,
there exists $j_\varepsilon$ such that $N_k(j)>e^{-j\varepsilon}\beff^j$ for all $k$, $F_{k}$, and $j>j_\varepsilon$.
\end{lemma}

Both proofs are in the supplement \refsec{app:digraph-proofs}.
\refig{fig:graph-beff} illustrates the intuition.
$N_{k}(j)$ counts states at depth $j$ in $T_k$, which do not intersect
$F_k \cup \braces{u\mid h(u)<k}$ (shown in shaded region).
It may create a chokepoint which temporarily limits the branching factor or the gradient,
but it disappears as it goes sufficiently far from the anchor $a_k$.

\begin{figure}[t]
\centering
\includegraphics[width=\linewidth]{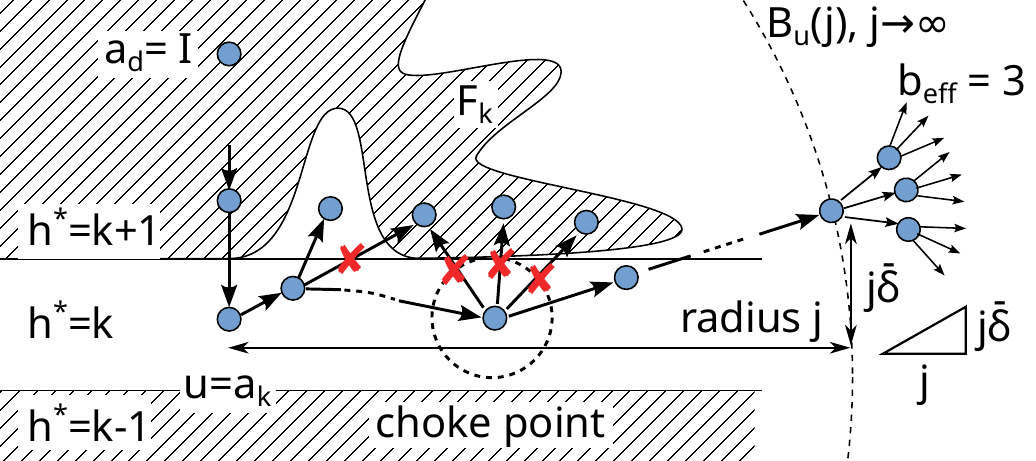}
\caption{Assumption \textbf{(A2)} assumes that,
if you go sufficiently further from $a_k$,
the effective branching factor converges.
Assumption \textbf{(A3)} makes a similar claim on $\gbar$.
}
\label{fig:graph-beff}
\end{figure}

\begin{theo}
\label{thm:digraph-main}

Fix $\varepsilon>0$, and let
$j_{\varepsilon}$ and $t_{\varepsilon}$ be the constants of \reflemmas{lem:qM}{thm:node-condition}.
Let $\ell:=\ln\beff-\varepsilon$,
$B:=(1+\varepsilon)A\gbar^{\gamma}$, and $J:=(\ell/B)^{1/\gamma}$,
and assume $\ell>0$, $\lfloor J\rfloor-1>j_{\varepsilon}$, and $J\ge2$.
Then there is a constant $K\ge0$ that depends only on $q_{M}$, $\varepsilon$, and $\gbar$ such that
\begin{align}
  \E[T] \;&\ge\; (d-1)\exp\!\left(\frac{\gamma}{\gamma+1}\,J\,\ell-2\ell-K\right), \notag \\
  J \;&=\; (1+\varepsilon)^{-1/\gamma}\,\frac{1}{\gbar}\Bigl(\frac{\ell}{A}\Bigr)^{1/\gamma}. \label{eq:digraph-main}
\end{align}
\end{theo}

\begin{proof}
By \reftheo{thm:brw}, $C_{2},\ldots,C_{d}$ are disjoint and do not contain $G$, thus
$\E[T]\ge\sum_{k=2}^{d}\E[|C_{k}|\mid F_{k}]$.
Fix $2\le k\le d$, $F_{k}$, and $j\ge1$, and derive the lower bound of each product in \refeq{eq:brw}.
For every $i$, $\gbar_{i,k}\le\gbar$ by (\textbf{A3}), and
since $q_{M}$ is non-increasing,
$q_{M}(\gbar_{i,k}\,i+1)\ge q_{M}(\gbar\,i+1)$.

Let $i_\varepsilon:=\lceil t_{\varepsilon}/\gbar\rceil$.
For any $i\ge i_\varepsilon$,
$\gbar\,i\ge t_{\varepsilon}$. From \reflemma{lem:qM}
\begin{align}
 q_{M}(\gbar\,i+1)
 &\ge\exp(-(1+\varepsilon)A\gbar^{\gamma}i^{\gamma})
 = e^{-B\,i^{\gamma}}.
\end{align}

We collect finitely many factors not covered by $i\ge i_\varepsilon$ into
$e^{-K}:=\prod_{i=1}^{i_\varepsilon-1}q_{M}(\gbar\,i+1)\le1$.
As a result,
\begin{align}
 \textstyle\prod_{i=1}^{j}q_{M}(\gbar_{i,k}\,i+1)
 &\textstyle\ge
 e^{-K}\prod_{i=i_\varepsilon}^{j} \exp(-B\,i^{\gamma}) \notag\\
 &\textstyle=
 \exp(-B\sum_{i=i_\varepsilon}^{j}i^{\gamma} - K) \notag\\
 &\textstyle\ge \exp\Bigl(-B\frac{(j+1)^{\gamma+1}}{\gamma+1}-K\Bigr),
\end{align}
because
$\sum_{i=i_\varepsilon}^{j}i^{\gamma}\le\sum_{i=1}^{j}i^{\gamma}\le\int_{1}^{j+1}\hspace{-0.5em}u^{\gamma}du\le\frac{(j+1)^{\gamma+1}}{\gamma+1}$.

We keep one term at $j=J$ of \refeq{eq:brw} as the lower bound.
From \reflemma{thm:node-condition},
there exists $j_\varepsilon$ such that $N_{k}(j)\ge e^{j\ell}$ for all $j>j_\varepsilon$
for every $k$ and $F_{k}$.
Then $\ln\E[|C_{k}|\mid F_{k}]\ge j\ell-\frac{B(j+1)^{\gamma+1}}{\gamma+1}-K$.
Apply \reflemma{lem:powmax} with $s=1$, $\ell=\ln\beff-\varepsilon$, this $B$, and $u_{0}=J$.
Since $J\ge2$, there is $j=\lfloor J\rfloor-1\ge1$, and
$j>j_{\varepsilon}$ by assumption, with $j\ell-\frac{B(j+1)^{\gamma+1}}{\gamma+1}\ge\frac{\gamma}{\gamma+1}J\ell-2\ell$.
Hence $\E[|C_{k}|\mid F_{k}]\ge\exp\bigl(\frac{\gamma}{\gamma+1}J\ell-2\ell-K\bigr)$ for every $k$ and $F_{k}$,
and summing over $2\le k\le d$ gives \refeq{eq:digraph-main}.
\end{proof}

As in the tree models, $J$ balances
the growth $\beff^{j}\approx e^{\ell j}$ of the states at depth $j$ (\textbf{A2}) and
the decreasing probability $\prod_{i\le j}q_{M}(\gbar\,i+1)\approx\exp(-B\frac{j^{\gamma+1}}{\gamma+1})$
that a path of length $j$ lies below $\theta_{k}$ (\textbf{A1}+\textbf{A3}).
Their product maximizes when
$(\ell j - B\frac{j^{\gamma+1}}{\gamma+1})' = \ell-Bj^{\gamma}=0$,
thus $j=(\ell/B)^{1/\gamma}=J$.
A heavier tail makes $\gamma$ smaller, and thus $J$ larger, increasing the depth of excursion and the runtime.

Another way to understand this result is by taking $\varepsilon\to0$,
which makes $\beff$ precise at each depth while keeping the graph assumption.
Then
$J\to\Delta^{*}/\gbar$ for $\Delta^{*}:=(\ln\beff/A)^{1/\gamma}$.
This suggests that
moving from a tree to a digraph causes
$b\mapsto\beff$ and $J^{*}\mapsto\Delta^{*}/\gbar$,
where $J^{*}=(\ln b/A)^{1/\gamma}$ is the depth in the tree model at which the offspring begins to die off.
For example, in Gaussian model,
$J^{*}=((\ln b) 2\sigma^2)^{1/2}=\sigma\sqrt{2\ln b}$, matching the results in \refsec{sec:gaussian}.
$\Delta^{*}/\gbar$ means that
in graphs, a \emph{flatter} $\hs$ (smaller $\gbar$)
deepens excursions by a factor of $1/\gbar$.

\section{Bounded Noise on Directed Graphs}
\label{sec:bounded}

(\textbf{A1}) fails only for lighter tails, e.g., bounded noise, but this is not a problem because they are benign for \gbfs.
Indeed, bounded noise keeps excursions bounded as long as $\hs$ keeps rising off the solution path.
We show this by the \emph{upper} bound theorem below.

Let $p=(s_{n},\cdots,s_{0})$ be a suboptimal solution returned by GBFS ($n\ge d$).
Let $H_k$ be a subgraph induced by $s_k$, and define $T_k$, $D_k(j)$ similarly.
Let $\gsub_{j,k}:=\min_{v\in D_{k}(j)}\frac{\hs(v)-\hs(s_{k-1})}{j+1}$ and
$\gsub:=\liminf_{j\to\infty}\gsub_{j,k}$.
Also let $\rho_{k}:=\max_{0\le i<k}\hs(s_{i})-\hs(s_{k-1})\ge0$ be how much $\hs$ rises again on $p$ after $s_{k-1}$, and
$\bar\rho:=\max_{k}\rho_{k}$.

\begin{theo}
\label{thm:bounded-digraph}
Assume that the noise is bounded by $R\ge0$,
i.e., $\forall s; |h(s)-\hs(s)|\le R$, and that $\gsub>0$.
Fix $\eta\in(0,\gsub)$, let $j_{\eta}$ satisfy $\gsub_{j,k}>\gsub-\eta$ for every $j>j_{\eta}$ and $k$.
Then
\begin{align*}
 T & \le n\,b^{\max(j_{\eta}+1,\,(2R+\bar\rho)/(\gsub-\eta))}.
\end{align*}
\end{theo}

The proof is in the supplement \refsec{app:bounded-proofs}.
The assumption $\gsub>0$ is essential, because even small bounded noise lets \gbfs explore a large plateau entirely.
The $\liminf$ tolerates states near $s_{k}$ that reduces $\hs$, which costs the depth $j_{\eta}$.
Defining $\gsub$ with $\inf$ instead of $\liminf$ removes $j_{\eta}$,
but it is too unrealistic because all states must be $\hs(v)\ge\hs(s_{k-1})$.

\section{Related Work}

The concept of tail distributions and its heaviness have been known to
play a significant role in heuristic search,
though in ways not necessarily the same as in this paper.
\citet{cohen2018fat,cohen2018local} empirically measured the search effort of GBFS under
a randomized version of a given heuristic $h$ that samples uniformly from $[(1-p)h(s), (1+p)h(s)]$ for some $p\in[0.05,0.1]$,
and showed that its runtime demonstrates a heavy tail behavior,
then proposed a random restart \gbfs inspired from CSP community that improves it.
UCT-Uniform \citep{asaiwissow2026extreme} uses Peaks-Over-Threshold extreme value theory
to back up the extrema reached by a Monte Carlo Tree Search with the Generalized Pareto distribution,
whose shape parameter $\xi$ plays the role of the tail index $\alpha$ above, i.e., $\xi>0$ is heavy-tailed,
$\xi=0$ exponential, $\xi<0$ short-tailed with a finite upper support.
Our analysis could be repurposed to analyze various search algorithms from statistical perspectives.

Existing work has also analyzed the effect of heuristic errors,
but they typically do not include statistical assumptions.
\citet{helmert2008good} analyzed \astar with heuristics whose absolute error is bounded by a constant in several planning domains, and
showed that the number of expansions grows exponentially.
\citet{Hoffmann05} empirically analyzed the delete-relaxation heuristics in domain-by-domain basis
and provided the taxonomy.

\section{Discussion and Conclusion}
\label{sec:conclusion}

We
modeled each heuristic value as a sample from distributions around the true cost-to-go $\hs(s)$, then
derived closed-form bounds of \gbfs's expected runtime under different distributions.
The key component of the analysis was the underestimation quantile $q(t)$ defined from the \emph{tail} of the distribution:
search difficulty is set by \emph{rare large mispredictions}, i.e., the \emph{tail} of the heuristic's error,
in combination with its variance, i.e., the \emph{typical} (=expected) squared misprediction $\Var[h]=\E[ (h(s) - \hs(s))^2 ]$.
For depth $d$ and branching factor $b$,
Gaussian distribution results in a lower bound $(d-1)\exp(\Omega(\sqrt{\Var[h]}(\ln b)^{3/2}))$,
while regularly varying distributions results in $(d-1)\exp(\Omega(\sqrt{\Var[h]}\,b^{1/\alpha}))$.
While they are both exponential,
the exponent in $b$ grows much faster in the latter (logarithmic vs. polynomial).
We also connect the results with the depth $J$ of the local minima:
$2\sqrt{\Var[h]\ln b}$ vs.\ $\sqrt{\Var[h]}\Theta(b^{1/\alpha})$.

We believe this is the first quantitative estimate of search effort in the agile search,
which leaves many improvements.
First,
we unrealistically assumed continuous distributions that include negative numbers \citep{nunez2024using}.
Second,
We did not show the corresponding upper bound except for bounded noise,
thus our lower bounds could be loose.
For example,
\reftheo{thm:brw} counts each state through one $T_{k}$ path,
while it can be expanded if any of its $H_k$ paths falls below $h(a_{k-1})$.
Also,
large $\hs$ plateaus at $j=0$ could dominate $j=J$ in \refeq{eq:ES}
in tasks with a high symmetry 
or in non-unit-cost domains with zero-cost edges \citep{asai2017tie,aghighi2016}.
Moreover,
$H_{k}$ also excludes dead ends.
They all make the bound loose.

\fontsize{9.5pt}{10.5pt}
\selectfont

\clearpage
\appendix
\setcounter{secnumdepth}{2}

\renewcommand{\thesection}{S\arabic{section}}
\renewcommand{\thetable}{S\arabic{table}}
\renewcommand{\thefigure}{S\arabic{figure}}
\renewcommand{\theequation}{S\arabic{equation}}
\renewcommand{\thestmt}{S\arabic{stmt}}

\section*{Appendix}

\section{General Proof Techniques Used in This Paper}
\label{app:techniques}

This section collects, as self-contained lemmas with full proofs, the general mathematical techniques that the proofs invoke,
so that those proofs can cite each by name instead of re-deriving it.
None of these facts are specific to \gbfs{} or to any particular noise model.
Techniques specific to one section are corresponding in the supplementary section.

\begin{defi}[Landau notation]
\label{def:landau}
Let $x\to x_{0}$ for some limit point $x_{0}$ (throughout this paper, $x_{0}$ is either $\infty$ or $0$, e.g.\ $d\to\infty$ or $dx^{2}\to0$), and
let $f,g$ be real-valued functions defined near $x_{0}$, with $g$ eventually non-zero.
Then:
\begin{itemize}
  \item $f=O(g)$ (``$f$ is at most on the order of $g$'') iff there exist a constant $C>0$ and
          a neighborhood $U$ of $x_{0}$ such that $|f(x)|\le C\,|g(x)|$ for every $x\in U$.
  \item $f=o(g)$ (``$f$ is of strictly smaller order than $g$'') iff $f(x)/g(x)\to0$ as $x\to x_{0}$;
          equivalently, for every $C>0$ there is a neighborhood $U$ of $x_{0}$ such that $|f(x)|\le C\,|g(x)|$ for every $x\in U$.
  \item $f=\Omega(g)$ iff $g=O(f)$.
  \item $f=\omega(g)$ iff $g=o(f)$; equivalently $f(x)/g(x)\to\infty$ as $x\to x_{0}$.
  \item $f=\Theta(g)$ iff $f=O(g)$ and $f=\Omega(g)$;
          equivalently, there exist constants $c_{1},c_{2}>0$ and
          a neighborhood $U$ of $x_{0}$ such that $c_{1}|g(x)|\le|f(x)|\le c_{2}|g(x)|$ for every $x\in U$.
\end{itemize}
In each case the implicit constant $C$ (or $c_{1},c_{2}$) and
neighborhood $U$ may depend on any quantity held fixed in the surrounding statement (e.g.\ $b$, when $b$ is fixed and $d\to\infty$), but
never on the quantity that is varying (e.g.\ $d$).
We write ``$f=1+O(g)$'' etc.\ for ``$f-1=O(g)$'', and similarly for $o,\Omega,\omega,\Theta$.
\end{defi}

\begin{lemma}[Chebyshev correlation inequality]
\label{lem:chebyshev}
For a real random variable $Z$ and non-decreasing functions $g_{1},\ldots,g_{j}:\R\to[0,1]$,
\begin{align*}
  \E\!\left[\prod_{i=1}^{j}g_{i}(Z)\right] \;\ge\; \prod_{i=1}^{j}\E[g_{i}(Z)].
\end{align*}
\end{lemma}
\begin{proof}
First let $j=2$.
Let $Z'$ be an independent copy of $Z$.
Since $g_{1},g_{2}$ are both non-decreasing, $g_{1}(Z)-g_{1}(Z')$ and $g_{2}(Z)-g_{2}(Z')$ always share the sign of $Z-Z'$ (or are zero).
So their product is non-negative, giving $0\le\E\bigl[(g_{1}(Z)-g_{1}(Z'))(g_{2}(Z)-g_{2}(Z'))\bigr]$.
Expand this product.
Using that $Z,Z'$ are \iid, $\E[g_{1}(Z)g_{2}(Z')]=\E[g_{1}(Z')g_{2}(Z)]=\E[g_{1}]\E[g_{2}]$, so
\begin{align*}
  0 \le 2\E[g_{1}(Z)g_{2}(Z)] - 2\E[g_{1}(Z)]\E[g_{2}(Z)],
\end{align*}
i.e.\ $\E[g_{1}(Z)g_{2}(Z)]\ge\E[g_{1}(Z)]\E[g_{2}(Z)]$.
For general $j$, induct on $j$.
Write $G(z):=\prod_{i=1}^{j-1}g_{i}(z)$; this is non-decreasing, being a product of non-negative non-decreasing functions.
By the $j=2$ case applied to $G$ and $g_{j}$, $\E[G(Z)g_{j}(Z)]\ge\E[G(Z)]\E[g_{j}(Z)]$.
By the inductive hypothesis, $\E[G(Z)]\ge\prod_{i=1}^{j-1}\E[g_{i}(Z)]$.
Combining the two gives $\E\bigl[\prod_{i=1}^{j}g_{i}(Z)\bigr]\ge\prod_{i=1}^{j}\E[g_{i}(Z)]$.
\end{proof}

\begin{lemma}[Union bound]
\label{lem:union}
For any events $A_{1},\ldots,A_{n}$ in a common probability space, $\Pr\bigl[\bigcup_{i}A_{i}\bigr]\le\sum_{i}\Pr[A_{i}]$,
equivalently $\Pr\bigl[\bigcap_{i}A_{i}^{c}\bigr]\ge1-\sum_{i}\Pr[A_{i}]$.
\end{lemma}
\begin{proof}
By induction on $n$.
For $n=2$, $\Pr[A_{1}\cup A_{2}]=\Pr[A_{1}]+\Pr[A_{2}]- \Pr[A_{1}\cap A_{2}]\le\Pr[A_{1}]+\Pr[A_{2}]$ since probabilities are non-negative.
Assuming the claim for $n-1$ events,
$\Pr\bigl[\bigcup_{i=1}^{n}A_{i}\bigr] \le\Pr\bigl[\bigcup_{i=1}^{n-1}A_{i}\bigr]+\Pr[A_{n}]\le\sum_{i=1}^{n-1}\Pr[A_{i}]+\Pr[A_{n}]$.
The equivalent form follows by taking complements:
$\bigcap_{i}A_{i}^{c}=\bigl(\bigcup_{i}A_{i}\bigr)^{c}$, so
$\Pr\bigl[\bigcap_{i}A_{i}^{c}\bigr]=1-\Pr\bigl[\bigcup_{i}A_{i}\bigr]\ge1-\sum_{i}\Pr[A_{i}]$.
\end{proof}

\section{Frozen Gaussian Noise (\refsec{sec:gaussian})}
\label{app:gaussian}

\begin{lemma}[Gaussian tail / Mills ratio bound \citep{gordon1941}]
\label{lem:mills}
For every $x>0$, writing $\phi(x):=\tfrac{1}{\sqrt{2\pi}}e^{-x^{2}/2}$ and $\Phi(-x):=\int_{x}^{\infty}\phi(t)\,dt$,
\begin{align*}
  \frac{\phi(x)}{x+1/x} \;\le\; \Phi(-x) \;\le\; \frac{\phi(x)}{x}.
\end{align*}
\end{lemma}
\begin{proof}
Let $g(t):=\phi(t)/t$.
Since $\phi'(t)=-t\,\phi(t)$,
\begin{align*}
  g'(t) &= \frac{\phi'(t)t-\phi(t)}{t^{2}} = -\phi(t)\bigl(1+1/t^{2}\bigr) \\
  &\le -\phi(t) \quad\text{for every }t>0.
\end{align*}
For any $T>x>0$, integrating this inequality over $[x,T]$ and evaluating the left side by the fundamental theorem of calculus,
\begin{align*}
  g(T)-g(x) = \int_{x}^{T} g'(t)\,dt \;\le\; \int_{x}^{T} -\phi(t)\,dt = -\int_{x}^{T}\phi(t)\,dt,
\end{align*}
i.e.\ $g(x) \ge g(T)+\int_{x}^{T}\phi(t)\,dt$.
Letting $T\to\infty$ (so $g(T)=\phi(T)/T\to0$ and $\int_{x}^{T}\phi(t)\,dt\to\Phi(-x)$) gives $g(x)\ge\Phi(-x)$, i.e.\ $\phi(x)/x\ge\Phi(-x)$,
the upper bound.

For the lower bound, let $h(t):=t\phi(t)/(t^{2}+1)$; a direct computation gives
\begin{align*}
  h'(t) = -\phi(t)\,\frac{t^{4}+2t^{2}-1}{(t^{2}+1)^{2}} \ge -\phi(t)
\end{align*}
for every $t>0$, since $t^{4}+2t^{2}-1\le t^{4}+2t^{2}+1=(t^{2}+1)^{2}$.
For any $T>x>0$, integrating over $[x,T]$,
\begin{align*}
  h(T)-h(x) = \int_{x}^{T} h'(t)\,dt \;\ge\; -\int_{x}^{T}\phi(t)\,dt,
\end{align*}
i.e.\ $h(x) \le h(T)+\int_{x}^{T}\phi(t)\,dt$.
Letting $T\to\infty$ (so $h(T)\to0$ and $\int_{x}^{T}\phi(t)\,dt\to\Phi(-x)$) gives $h(x)\le\Phi(-x)$,
i.e.\ $\Phi(-x)\ge x\phi(x)/(x^{2}+1)=\phi(x)/(x+1/x)$.
\end{proof}

\label{app:gaussian-main}

\begin{restate}{Theorem}{thm:gaussian-main}
In \refmodel{mod:M}, let $L:=\ln b$, and assume $b\ge8$ (so $L\ge2$) and $\sigma\sqrt{L}\ge1$.
Then the number of expansions $T$ satisfies
\begin{align*}
  \E[T] \;&\ge\; (d-1)\exp\!\left((1-\varepsilon_{b})\,\frac{4\sigma L^{3/2}}{3}-4L-\sqrt{2L}\right), \\
  \varepsilon_{b} \;&:=\; \frac{3\bigl(\tfrac12\ln(2\pi)+\ln(1+2L)+1\bigr)}{2L}.
\end{align*}
\end{restate}

\begin{proof}
By \refeq{eq:qgauss}, $\mu_{i}=b\,\Phi(-x_{i})$ with $x_{i}:=\frac{i+1}{\sqrt{2}\sigma}$.
By \reflemma{lem:branching} and because a sum of non-negative terms is at least any one of them,
we choose an arbitrary $j=J$ and
\begin{align*}
 \E[S_{k}]
 \ge \Bigl(1-\frac1b\Bigr)\sum_{j\ge1}\prod_{i=1}^{j}\mu_{i}
 \ge \Bigl(1-\frac1b\Bigr) \prod_{i=1}^{J}\mu_{i}.
\end{align*}
For a tighter bound,
we prefer $J$ that makes $\prod_{i=1}^{j}\mu_{i}$ as large as possible,
but $J$ does not have to be the exact maximizer $J^*=\argmax_j \prod_{i=1}^{j}\mu_{i}$
and the lower bound still holds.
Next, we bound $\ln\prod_{i=1}^{J}\mu_{i}$ from below:
\begin{align}
 \ln\prod_{i=1}^{J}\mu_{i}
 &= \sum_{i=1}^{J} \Bigl(L + \ln \Phi(-x_i)\Bigr)
 \label{appeq:thm3-derive}
\end{align}
Using the left half of the Mills ratio bound (\refeq{eq:mills}),
\begin{align*}
  \ln\Phi(-x) \;\ge\; -\frac{x^{2}}{2}-\ln\sqrt{2\pi}-\ln\frac{x^2+1}{x}.
\end{align*}
Continuing \refeq{appeq:thm3-derive},
\begin{align}
 \text{\refeq{appeq:thm3-derive}}
 &\ge
 \underbrace{JL -\sum_{i=1}^{J}\frac{x_{i}^{2}}{2}}_{f(J)}
 \underbrace{-\sum_{i=1}^{J}\ln\sqrt{2\pi}\frac{x_{i}^2+1}{x_{i}}}_{g(J)}.
 \label{appeq:mainthree}
\end{align}
Since $J$ does not have to be the exact maximizer $J^*$,
we choose it arbitrarily as the maximizer of the first two terms $f(J)$.
The increment of $f(j)$ is
\begin{align*}
  f(j)-f(j-1) \;=\; L-\frac{(j+1)^{2}}{4\sigma^{2}},
\end{align*}
which is strictly decreasing in $j$, and is non-negative if and only if $j+1\le2\sigma\sqrt{L}$.
Thus $f$ increases up to the largest integer $j$ with $j+1\le2\sigma\sqrt{L}$, and decreases afterwards.
That is, $f$ is maximized at $J=\lfloor 2\sigma\sqrt{L}\rfloor-1$,
and $J\ge1$ because $\sigma\sqrt{L}\ge1$.

Next we bound \refeq{appeq:mainthree} at $j=J$, and combine the results.
Using $\sum_{i=1}^{J}(i+1)^{2}=\frac{J^3}{3}+\frac{3J^2}{2}+\frac{13J}{6}$
and $\prod_{i=1}^{J}x_{i}=(J+1)!/(\sqrt{2}\sigma)^{J}$, continuing \refeq{appeq:mainthree},
\begin{align}
 \text{\refeq{appeq:mainthree}}
 &=
 J(L-\ln\sqrt{2\pi})
 -\sum_{i=1}^{J}\frac{x_{i}^{2}}{2}
 -\sum_{i=1}^{J}\ln\frac{x_{i}^2+1}{x_{i}}\notag\\
 &=
 J(L-\ln \sqrt{2\pi})
 -\frac{\sum_{i=1}^{J} {(i+1)^{2}}}{4\sigma^2}
 -\sum_{i=1}^{J}\ln\frac{x_{i}^2+1}{x_{i}}\notag\\
 &=
 J(L-\ln \sqrt{2\pi})
 -\frac{\frac{J^3}{3}+\frac{3J^2}{2}+\frac{13J}{6}}{4\sigma^2}
 -\sum_{i=1}^{J}\ln\frac{x_{i}^2+1}{x_{i}}\notag\\
 &=
 \underbrace{
 -\frac{J^3}{12\sigma^2}
 -\frac{3J^2}{8\sigma^2}
 -\frac{13J}{24\sigma^2}
 -J\ln \sqrt{2\pi}
 +JL}_{\text{I}}\notag\\
 &-\underbrace{\sum_{i=1}^{J}\ln\parens{x_{i}^2+1}}_{\text{II}}
 +\underbrace{\ln\frac{(J+1)!}{\parens{\sqrt{2}\sigma}^{J}}}_{\text{III}}.
 \label{appeq:I-II-III}
\end{align}

\emph{Term I.}
First, $\sigma\sqrt{L}\ge1$ gives $1/\sigma\le\sqrt{L}$.
Next, since $J=\lfloor2\sigma\sqrt{L}\rfloor-1$, we have
\begin{align}
 2\sigma\sqrt{L}-1 &\;\le\; J+1\;\le\; 2\sigma\sqrt{L}\notag\\
 \Leftrightarrow\quad
 2\sigma\sqrt{L}-2 &\;\le\; J  \;\le\; 2\sigma\sqrt{L}-1 \;\le\; 2\sigma\sqrt{L}. \label{appeq:Jrange}
\end{align}
From this,
$(J+1)^{2}\le4\sigma^{2}L$, and hence $J^{3}\le J(J+1)^{2}\le 4\sigma^{2}LJ$.
Also $J^{2}\le4\sigma^{2}L$.
Therefore
$\frac{J^{3}}{12\sigma^{2}}\le\frac{JL}{3}$,
$\frac{3J^{2}}{8\sigma^{2}}\le\frac{3L}{2}$, and
$\frac{13J}{24\sigma^{2}}\le\frac{13\cdot2\sigma\sqrt{L}}{24\sigma^{2}}=\frac{13\sqrt{L}}{12\sigma}\le\frac{13L}{12}$.
Using these,
\begin{align*}
 \text{I} \;
 &\ge -\frac{JL}{3}-\frac{3L}{2}-\frac{13L}{12}-2\sigma\sqrt{L}\ln\sqrt{2\pi}+JL \\
 &=   \frac{2}{3}JL-\frac{31L}{12}-2\sigma\sqrt{L}\ln\sqrt{2\pi} \\
 &\ge \frac{(2\sigma\sqrt{L}-2)2L}{3}-\frac{31L}{12}-2\sigma\sqrt{L}\ln\sqrt{2\pi}\\
 &\ge \frac{4\sigma L^{3/2}}{3}-\frac{47L}{12}-2\sigma\sqrt{L}\ln\sqrt{2\pi}.
\end{align*}

\emph{Term II.}
Because $x_{i}^{2}\le2L$, $\text{II}\le J\ln(1+2L)\le2\sigma\sqrt{L}\ln(1+2L)$.

\emph{Term III.}
Let $n:=J+1$.
By $n!\ge(n/e)^{n}$,
\begin{align*}
  \text{III} \;\ge\; n\ln\frac{n}{e}-(n-1)\ln\bigl(\sqrt2\sigma\bigr)
  \;=\; n\ln\frac{n}{\sqrt2\sigma}-n+\ln\bigl(\sqrt2\sigma\bigr).
\end{align*}
Here $n>2\sigma\sqrt{L}-1\ge\sigma\sqrt{L}$ because $\sigma\sqrt{L}\ge1$, so $\frac{n}{\sqrt2\sigma}>\sqrt{L/2}\ge1$ because $L\ge2$.
Hence $n\ln\frac{n}{\sqrt2\sigma}\ge0$.
Also $n\le2\sigma\sqrt{L}$, and $\sigma\ge1/\sqrt{L}$ gives $\ln(\sqrt2\sigma)\ge-\ln\sqrt{L/2}\ge-\sqrt{L/2}$ by $\ln z\le z$.
Thus $\text{III}\ge-2\sigma\sqrt{L}-\sqrt{L/2}$.

\emph{Combining.}
$\ln(1-\frac{1}{x})$ is monotonically increasing for $x>0$, thus
$\ln(1-\frac{1}{b})\ge \ln(1-\frac{1}{8})=\ln\frac{7}{8}$ because $b>8$, and $\ln\frac{7}{8}\ge \ln \frac{1}{e}=-1$.
Let $D:=\ln\sqrt{2\pi}+\ln(1+2L)+1$.
Insert the bounds on I, II, III in \refeq{appeq:I-II-III}:
\begin{align*}
 &\ln\Bigl(\Bigl(1-\frac1b\Bigr)\prod_{i=1}^{J}\mu_{i}\Bigr)
 \;\ge\; -1+\text{I}-\text{II}+\text{III} \\
 &\ge \frac{4\sigma L^{3/2}}{3}-2\sigma\sqrt{L}\,D-\frac{47L}{12}-1-\sqrt{L/2} \\
 &\ge \frac{4\sigma L^{3/2}}{3}-2\sigma\sqrt{L}\,D-4L-\sqrt{2L}.
\end{align*}
The last step uses
$\frac{47L}{12}<4L$ and
$1+\sqrt{L/2}\le \sqrt{2L}$.
The latter holds because
$\sqrt{2}+\sqrt{L}\le 2\sqrt{L}$, because
$\sqrt{2}\le \sqrt{L}$, because $2\le L$.
Finally, $2\sigma\sqrt{L}\,D=\frac{4\sigma L^{3/2}}{3}\cdot\frac{3D}{2L}=\frac{4\sigma L^{3/2}}{3}\,\varepsilon_{b}$.
So $\E[S_{k}]\ge\exp\bigl((1-\varepsilon_{b})\tfrac{4\sigma L^{3/2}}{3}-4L-\sqrt{2L}\bigr)$ for every $k\ge2$.
Since this holds for every $k\ge2$ and $S_{1}\ge0$,
$\E[T]=d+\sum_{k=1}^{d}\E[S_{k}]\ge d+\sum_{k=2}^{d}\E[S_{k}]\ge(d-1)\exp\bigl((1-\varepsilon_{b})\tfrac{4\sigma L^{3/2}}{3}-4L-\sqrt{2L}\bigr)$,
which is \refeq{eq:main}.
\end{proof}

\section{Regularly Varying Noise (\refsec{sec:lomax})}
\label{app:lomax}

\begin{theo}[Uniform convergence for regularly varying functions \citep{bingham1987regular}]
\label{thm:uct}
Let $G:[0,\infty)\to(0,\infty)$ be measurable and regularly varying at infinity with index $-\alpha$, i.e.,
\begin{align*}
  \lim_{z\to\infty}\frac{G(cz)}{G(z)} \;=\; c^{-\alpha} \qquad\text{for every fixed }c>0.
\end{align*}
Then the convergence is uniform in $c$ on every compact subset of $(0,\infty)$, i.e.,
for every compact $K\subset(0,\infty)$,
\begin{align*}
  \Delta_{K}(z) \;:=\; \sup_{c\in K}\Bigl|\frac{G(cz)}{G(z)}-c^{-\alpha}\Bigr| \;\to\; 0 \qquad (z\to\infty).
\end{align*}
In particular, for every $\epsilon\in(0,1)$,
\begin{align*}
  \sup_{v\in[\epsilon,1]}\Bigl|\ln\frac{G(vz)}{G(z)}+\alpha\ln v\Bigr| \;\to\; 0 \qquad (z\to\infty).
\end{align*}
\end{theo}

\begin{lemma}[Logarithm of a slowly varying function]
\label{lem:slowlog}
Let $L:[0,\infty)\to(0,\infty)$ be measurable and slowly varying, i.e., $L(cx)/L(x)\to1$ as $x\to\infty$ for every fixed $c>0$.
Then $\ln L(x)/\ln x\to0$ as $x\to\infty$, i.e., $L(x)=o(\ln x)=x^{o(1)}$.
\end{lemma}
\begin{proof}
Fix $\varepsilon>0$.
$L$ is regularly varying with index $0$, so \reftheo{thm:uct} with $\alpha=0$ and $K=[1,2]$ gives $x_{0}>1$ such that
$|\ln L(cx)-\ln L(x)|\le\varepsilon$ for every $x\ge x_{0}$ and every $c\in[1,2]$.
Any $x\ge x_{0}$ can be written as $x=c\,2^{k}x_{0}$ with an integer $k\ge0$ and $c\in[1,2)$,
where $k\le\log_{2}(x/x_{0})$.
Moving from $x_{0}$ to $x$ by $k$ doublings followed by one scaling by $c$,
each step changes $\ln L$ by at most $\varepsilon$, so
\begin{align*}
  |\ln L(x)| \;&\le\; |\ln L(x_{0})|+(k+1)\varepsilon\\
  \;&\le\; |\ln L(x_{0})|+\varepsilon\Bigl(\frac{\ln(x/x_{0})}{\ln2}+1\Bigr).
\end{align*}
Dividing by $\ln x$ and letting $x\to\infty$ gives $\limsup_{x\to\infty}|\ln L(x)|/\ln x\le\varepsilon/\ln2$.
Since $\varepsilon>0$ is arbitrary, the limit is $0$.
\end{proof}

\begin{restate}{Corollary}{cor:lomax}
In \refmodel{mod:lomax}, let $\ell:=\ln(b/4)$ and $x^{*}:=(b/4)^{1/\alpha}-1$, and assume $b>4$ and $\lambda x^{*}\ge3$.
Then the expected number of expansions $\E[T]$ is lower bounded by $(d-1)\exp(E_{b})$ where
\begin{align}
 E_{b}:=\lambda\bigl(\alpha x^{*}-\ell\bigr)-\ln\frac{b^4}{8(b-1)}.
 \label{eq:lomax}
\end{align}
Moreover, the leading term of $E_{b}$ is $\alpha\lambda x^{*}=\sqrt{\Var[h]}\,\Theta(b^{1/\alpha})$,
and hence $E_{b}=\sqrt{\Var[h]}\,\Theta(b^{1/\alpha})$.
\end{restate}

\begin{proof}
For $J$, solve $\bar F(J)=\frac12(1+J/\lambda)^{-\alpha}=2/b$, which gives $J=\lambda((b/4)^{1/\alpha}-1)=\lambda x^{*}$.
Since $\lambda=\sqrt{\Var[h]}\sqrt{(\alpha-1)(\alpha-2)/2}$ and $\alpha$ is fixed, $J=\sqrt{\Var[h]}\,\Theta(b^{1/\alpha})$.
For $E_{b}$:
Here $\bar F(x)=\frac12(1+x/\lambda)^{-\alpha}$ and $J=\lambda x^{*}\ge3$ by assumption.
As in the proof of \refcorol{cor:rv-scale}, $E_{b}=I_{b}-\ln\frac{b^4}{8(b-1)}$ where
$I_{b}:=\int_{0}^{J}\ln\frac{\bar F(u)}{\bar F(J)}du$,
thus it remains to compute $I_{b}$.
Let $y:=x^{*}+1=1+J/\lambda$ and $g(u):=\ln(1+u/\lambda)$.
Then $\bar F(J)=\frac12y^{-\alpha}=\frac2b$ gives $\alpha\ln y=\ell$, and
\begin{align*}
  \ln\frac{\bar F(u)}{\bar F(J)}=\alpha\bigl(\ln y-g(u)\bigr),
  \qquad
  \int_{0}^{J}g(u)du=\lambda(y\ln y-x^{*}).
\end{align*}
Therefore
\begin{align*}
  I_{b}
  &= \alpha\Bigl(J\ln y-\int_{0}^{J}g(u)du\Bigr)\\
  &= \alpha\lambda\bigl(x^{*}\ln y-y\ln y+x^{*}\bigr)\\
  &= \lambda\bigl(\alpha x^{*}-\ell\bigr),
\end{align*}
where the last step uses $y-x^{*}=1$ and $\alpha\ln y=\ell$.
Combining this with $E_{b}=I_{b}-\ln\frac{b^4}{8(b-1)}$ gives \refeq{eq:lomax}.
For the leading term, $\Var[h]=\frac{2\lambda^{2}}{(\alpha-1)(\alpha-2)}$ gives $\lambda=\sqrt{\Var[h]}\sqrt{(\alpha-1)(\alpha-2)/2}$,
so $\lambda$ is $\sqrt{\Var[h]}$ times a constant depending only on $\alpha$.
Also $x^{*}=\Theta(b^{1/\alpha})$, and $\ell=\alpha\ln(1+x^{*})$ gives $\alpha x^{*}-\ell=\alpha(x^{*}-\ln(1+x^{*}))=\Theta(x^{*})$ as $b\to\infty$.
Thus $I_{b}=\lambda(\alpha x^{*}-\ell)=\sqrt{\Var[h]}\,\Theta(b^{1/\alpha})$,
and the remaining term $-\ln\frac{b^4}{8(b-1)}$ is $O(\ln b)=b^{o(1)}$, which is absorbed into the leading term, so $E_{b}=\sqrt{\Var[h]}\,\Theta(b^{1/\alpha})$.
\end{proof}

\section{General Directed State Spaces (\refsec{sec:digraph})}
\label{app:digraph-proofs}

\begin{lemma}[Examples of (\textbf{A1})]
\label{lem:a1-examples}
(i) The Gaussian noise of \refmodel{mod:M} satisfies (\textbf{A1}) with $\gamma=2$ and $A=\frac{1}{2\sigma^{2}}$.
(ii) The regularly varying noise of \refmodel{mod:rv} satisfies (\textbf{A1}) with every $\gamma>0$ and every $A>0$.
\end{lemma}

\begin{proof}
Fix $\varepsilon>0$.

(i) Here $\bar F(x)=\Phi(-u)$ where $u:=x/\sigma$.
By the lower bound of \reflemma{lem:mills}, for every $x>0$,
\begin{align*}
  \bar F(x) \;\ge\; \frac{\phi(u)}{u+1/u} \;=\; \frac{e^{-u^{2}/2}}{\sqrt{2\pi}\,(u+1/u)}.
\end{align*}
For $u\ge1$, $u+1/u\le2u$, thus $\sqrt{2\pi}(u+1/u)\le2\sqrt{2\pi}\,u\le e^{\varepsilon u^{2}/2}$ for every sufficiently large $u$,
because $\ln(2\sqrt{2\pi}\,u)=o(u^{2})$.
For such $u$,
\begin{align*}
  \bar F(x) \;\ge\; e^{-(1+\varepsilon)u^{2}/2} \;=\; \exp\Bigl(-(1+\varepsilon)\frac{1}{2\sigma^{2}}x^{2}\Bigr),
\end{align*}
which is (\textbf{A1}) with $\gamma=2$ and $A=\frac{1}{2\sigma^{2}}$.

(ii) Fix any $\gamma>0$ and $A>0$.
Let $z:=x/\lambda$, so that $\bar F(x)=\bar F_{0}(z)=z^{-\alpha}L(z)$.
By \reflemma{lem:slowlog}, $\ln L(z)/\ln z\to0$, thus there is $z_{0}>1$ such that $\ln L(z)\ge-\ln z$ for every $z\ge z_{0}$.
Then
\begin{align*}
  \ln\bar F(x) \;=\; -\alpha\ln z+\ln L(z) \;\ge\; -(\alpha+1)\ln z \;=\; -(\alpha+1)\ln(x/\lambda)
\end{align*}
for every $x\ge\lambda z_{0}$.
Since $\ln(x/\lambda)=o(x^{\gamma})$, there is $x_{\varepsilon}\ge\lambda z_{0}$ such that $(\alpha+1)\ln(x/\lambda)\le(1+\varepsilon)Ax^{\gamma}$
for every $x\ge x_{\varepsilon}$.
Hence $\bar F(x)\ge\exp(-(1+\varepsilon)Ax^{\gamma})$ for every $x\ge x_{\varepsilon}$.
\end{proof}

\begin{restate}{Lemma}{lem:levels}
(i) $\hs(a_{k})=k$ for $1\le k\le d$.
For $2\le k\le d$,
(ii) $a_{k}$ expands before $a_{k-1}$,
(iii) $a_{k-1}\in E_{k}$,
(iv) no state $v$ with $\hs(v)\le k-1$ is generated before $a_{k}$ expands, and
(v) for every path $(a_{k}=v_{0},v_{1},\ldots,v_{j})$ with $h(v_{i})<h(a_{k-1})$ for every $i\ge1$,
\gbfs expands every $v_{i}$ before $a_{k-1}$.
\end{restate}

\begin{proof}
Every state other than $I$ is generated when its parent is expanded, and $\hs(u)\le 1+\hs(v)$ for every edge $(u,v)$.
(iv) The parent $u$ of such $v$ has $\hs(u)\le k$, and no state with $\hs\le k$ is expanded before $a_{k}$.
(i) If $k=d$, $a_{d}=I$.
Otherwise, the parent of $a_{k}$ is expanded before $a_{k}$, thus it has $\hs>k$, and therefore $\hs(a_{k})\ge k$.
(ii) $\hs(a_{k-1})\le k-1<k=\hs(a_{k})$, thus $a_{k-1}\ne a_{k}$, and $a_{k}$ is the first expanded state with $\hs\le k$.
(iii) $\hs(a_{k-1})=k-1$ by (i).
Every ancestor of $a_{k-1}$ is expanded before $a_{k-1}$, thus has $\hs\ge k$,
and the parent pointers give a path from $I$ to $a_{k-1}$ through these ancestors.
(v) Suppose that some $v_{i}$ is not expanded when \gbfs selects $a_{k-1}$, and let $v_{i}$ be the first such state on the path.
Then $i\ge1$ because $a_{k}$ is expanded before $a_{k-1}$ by (ii),
and $v_{i-1}$ is expanded, so $v_{i}$ is open.
\gbfs selects a state with the minimum $h$ among the open states, thus $h(a_{k-1})\le h(v_{i})<h(a_{k-1})$, a contradiction.
\end{proof}

\begin{restate}{Lemma}{lem:qM}
\begin{enumerate}
 \item Let $y_{M}\ge0$ satisfy $\bar F(y_{M})\le\frac{1}{2M}$.
       Then $q_{M}(t)\ge\frac12\bar F(t+y_{M})$ for every $t\ge0$.
 \item For any $\varepsilon>0$ there is $t_{\varepsilon}$ with
       $q_{M}(t+1)\ge\exp(-(1+\varepsilon)At^{\gamma})$ for all $t\ge t_{\varepsilon}$.
\end{enumerate}
\end{restate}

\begin{proof}
\emph{(Proof for 1.)}
$y_{M}$ exists because $\bar F(x)\to0$ as $x\to\infty$.
Let $u,v_{1},\ldots,v_{M}$ be as in \refeq{eq:qM} and $c:=\hs(v_{i})$.
$h(u)<\min_{i}h(v_{i})$ holds if $h(u)<c-y_{M}$ and $h(v_{i})\ge c-y_{M}$ for every $i$.
The first event has probability $\bar F(t+y_{M})$ by symmetry.
By the union bound (\reflemma{lem:union}), the second has probability at least $1-M\bar F(y_{M})\ge\frac12$.
The two events are independent, therefore we take their product, which shows the claim.

\emph{(Proof for 2.)}
Fix $\varepsilon>0$ and let $\varepsilon':=\varepsilon/3$, and
let $x_{\varepsilon'}$ be the constant of (\textbf{A1}) for $\varepsilon'$, i.e., $\bar F(x)\ge\exp(-(1+\varepsilon')Ax^{\gamma})$ for all $x\ge x_{\varepsilon'}$.
Choose $t_{\varepsilon}>0$ such that for every $t\ge t_{\varepsilon}$,
\begin{enumerate}
 \item[(a)] $t+1+y_{M}\ge x_{\varepsilon'}$, so that (\textbf{A1}) applies at $t+1+y_{M}$,
 \item[(b)] $(1+\varepsilon')\bigl(1+\frac{1+y_{M}}{t}\bigr)^{\gamma}\le1+2\varepsilon'$, and
 \item[(c)] $\ln2\le\varepsilon'At^{\gamma}$.
\end{enumerate}
Such $t_{\varepsilon}$ exists because
(a) holds for all large $t$,
(b) holds for all large $t$ since $(1+\frac{1+y_{M}}{t})^{\gamma}\to1$ and $1+\varepsilon'<1+2\varepsilon'$, and
(c) holds for all large $t$ since $\ln2/(At^{\gamma})\to0$.
For $t\ge t_{\varepsilon}$, the first claim applied to $t+1$ and then (\textbf{A1}) by (a) give
\begin{align*}
 \ln q_{M}(t+1)
 &\ge -\ln2-(1+\varepsilon')A(t+1+y_{M})^{\gamma}\\
 &= -\ln2-(1+\varepsilon')\Bigl(1+\tfrac{1+y_{M}}{t}\Bigr)^{\gamma}At^{\gamma}\\
 &\ge -\varepsilon'At^{\gamma}-(1+2\varepsilon')At^{\gamma}
 = -(1+\varepsilon)At^{\gamma},
\end{align*}
where the last inequality uses (c) and (b), respectively.
For example, the Gaussian noise $N(0,\sigma^{2})$ has $\bar F(x)=\Phi(-x/\sigma)$, and
\reflemma{lem:mills} gives the condition with $\gamma=2$ and $A=\frac{1}{2\sigma^{2}}$.
A regularly varying $\bar F$ satisfies the condition with every $\gamma>0$ and every $A>0$
because $\ln\bar F(x)=O(\ln x)$.
\end{proof}

\begin{restate}{Lemma}{thm:node-condition}
Assume (\textbf{A2}) of \reftheo{thm:digraph-main}.
For any $\varepsilon>0$,
there exists $j_\varepsilon$ such that $N_k(j)>e^{-j\varepsilon}\beff^j$ for every $k$, $F_{k}$, and $j>j_\varepsilon$.
\end{restate}

\begin{proof}
 From the definition,
 $\forall\eta>0$, $\exists j_\eta\in \Z^{+}$ such that
 $|N_k(j)^{1/j}-\beff|<\eta$ for every $k$, $F_{k}$, and $j>j_\eta$.
 For any given $\varepsilon$ pick $\eta=\beff(1-e^{-\varepsilon})$ and let $j_\varepsilon=j_\eta$.
 Then
 $N_k(j)^{1/j}>\beff-\eta=\beff e^{-\varepsilon} \iff N_k(j)>e^{-j\varepsilon}\beff^j.$
\end{proof}

\begin{lemma}[Maximising a power law exponent]
\label{lem:powmax}
Let $\gamma>0$, $\ell>0$, $B>0$, and let $s\in\{1,2\}$.
For an integer $j\ge1$ let
\begin{align*}
  f_{s}(j) \;:=\; j\ell-\frac{B\,(j+s)^{\gamma+1}}{\gamma+1}.
\end{align*}
Let $u_{0}:=(\ell/B)^{1/\gamma}$, and suppose $u_{0}\ge s+1$.
Then the integer $j:=\lfloor u_{0}\rfloor-s\ge1$ satisfies
\begin{align*}
  f_{s}(j) \;\ge\; \frac{\gamma}{\gamma+1}\,u_{0}\,\ell-(s+1)\,\ell .
\end{align*}
\end{lemma}
\begin{proof}
Put $u:=j+s=\lfloor u_{0}\rfloor$, so $j\ge1$ because $u_{0}\ge s+1$.
Then $f_{s}(j)=g(u)-s\ell$ with $g(u):=u\ell-\frac{B\,u^{\gamma+1}}{\gamma+1}$.
The derivative $g'(u)=\ell-Bu^{\gamma}$ satisfies $0\le g'(u)\le\ell$ on $[0,u_{0}]$, since $Bu_{0}^{\gamma}=\ell$.
So $g$ is non-decreasing on $[0,u_{0}]$, and $g(u_{0})-g(u)\le\ell\,(u_{0}-u)\le\ell$, because $u_{0}-u<1$.
Also $g(u_{0})=u_{0}\ell-\frac{u_{0}\cdot Bu_{0}^{\gamma}}{\gamma+1}=u_{0}\ell\bigl(1-\frac1{\gamma+1}\bigr)=\frac{\gamma}{\gamma+1}u_{0}\ell$.
Hence $f_{s}(j)\ge g(u_{0})-\ell-s\ell$.
\end{proof}

\section{Bounded Noise on Directed Graphs (\refsec{sec:bounded})}
\label{app:bounded-proofs}

\begin{restate}[full form]{Theorem}{thm:bounded-digraph}
In \refmodel{mod:G},
assume that the noise is bounded by $R\ge0$,
i.e., $\forall s; |h(s)-\hs(s)|\le R$, and that $\gsub>0$.
Fix $\eta\in(0,\gsub)$, let $j_{\eta}$ satisfy $\gsub_{j,k}>\gsub-\eta$ for every $j>j_{\eta}$ and $k$, and
let $\bar J_k:=\frac{2R+\rho_{k}}{\gsub-\eta}$ and $D_{k}:=\max(j_{\eta},\lfloor\bar J_k\rfloor-1)$.
Then
\begin{align*}
 T &\le n+\sum_{k=1}^{n}\sum_{j=1}^{D_{k}}N_{k}(j) \le n\,b^{\max(j_{\eta}+1,\,(2R+\bar\rho)/(\gsub-\eta))}.
\end{align*}
\end{restate}

\begin{proof}
Let $v\notin p$ be a state that \gbfs expands.
Follow the parent pointers from $v$ to the first state on $p$, and
let $v=u_{0},u_{1},\ldots,u_{r}=s_{m}$ be the states on the way.
Each $u_{i}$ with $i<r$ is not on $p$ and is generated when its parent $u_{i+1}$ is expanded, thus it is expanded after $s_{m}$.
Therefore $v\in H_{m}$.
Let $k$ be such that $v$ is expanded after $s_{k}$ and before $s_{k-1}$.
Since $s_{m}$ is expanded before $v$, we have $m\ge k$.
When $v$ is expanded, $s_{k-1}$ is open, thus $h(v)\le h(s_{k-1})$, and the noise bound gives
\begin{align*}
 \hs(v)-R &\le h(v)\le h(s_{k-1})\\
 &\le\hs(s_{k-1})+R\le\hs(s_{m-1})+\rho_{m}+R.
\end{align*}
Hence $\hs(v)-\hs(s_{m-1})\le 2R+\rho_{m}$.
Let $v\in D_{m}(j)$.
If $j>j_{\eta}$, then $(\gsub-\eta)(j+1)<\gsub_{j,m}(j+1)\le\hs(v)-\hs(s_{m-1})\le 2R+\rho_{m}$,
i.e., $j+1<\bar J_{m}$, thus $j\le\lfloor\bar J_{m}\rfloor-1$.
Otherwise, $j\le j_{\eta}$.
Thus every expanded state not on $p$ is counted by $N_{m}(j)$ for some $m$ and some $1\le j\le D_{m}$, and
the $n$ states $s_{n},\ldots,s_{1}$ give the remaining expansions, which shows the first inequality.
The second follows from $N_{k}(j)\le b^{j}$, $\sum_{j=1}^{D}b^{j}\le b^{D+1}-1$ for $b\ge2$, and
$D_{k}+1\le\max(j_{\eta}+1,\bar J_{k})\le\max(j_{\eta}+1,(2R+\bar\rho)/(\gsub-\eta))$.
\end{proof}

\end{document}